\documentclass[aps,preprint]
{revtex4}
\usepackage{graphicx}
\usepackage{bm}

\usepackage{overpic}

\usepackage{amssymb}
\usepackage{slashed}
\usepackage{xcolor}
\usepackage{combelow}

\usepackage{mathtools}
\usepackage{subfigure}

\definecolor{carminepink}{rgb}{0.92, 0.3, 0.26}
\definecolor{cobalt}{rgb}{0.0, 0.28, 0.67}
\definecolor{cerulean}{rgb}{0.0, 0.48, 0.65}

\newcount\Comments
\newcommand{\kibitz}[2]{\ifnum\Comments=1\textcolor{#1}{#2}\fi}

\newcommand*{\affmark}[1][*]{\textsuperscript{#1}}

\begin{document}
\title{Sparse-grid sensitivity analysis and reduced modeling of the GEMX/CST gyrokinetic model for power handling}

\author{Calder Haubrich\affmark[1] }\thanks{corresponding author's Email: calder.haubrich@colorado.edu}
\author{Ionu\cb{t}-Gabriel Farca\cb{s}\affmark[2]}
\author{Zhichen Feng\affmark[3]}
\author{James Myra\affmark[4]}
\author{Yang Chen\affmark[5]}
\author{Scott Parker\affmark[1,3]}

\affiliation{\affmark[1]\small{Department of Physics, University of Colorado, Boulder CO, USA}}
\affiliation{\affmark[2]\small{Department of Mathematics and Division of Computational Modeling and Data Analytics, Virginia Tech, Blacksburg VA, USA}}
\affiliation{\affmark[3]\small{Renewable and Sustainable Energy Institute, University of Colorado, Boulder, Boulder, CO, 80309, USA}}
\affiliation{\affmark[4]\small{Lodestar Research Corporation, Broomfield, Colorado, 80023, USA (retired),}}
\affiliation{\affmark[5]\small{Center for Integrated Plasma Studies, University of Colorado, Boulder, CO, 80309, USA,}}

\begin{abstract}

\end{abstract}

\begin{abstract}
Predicting the divertor heat-flux falloff length, $\lambda_q$, is central to assessing power handling in tokamaks.
We investigate how uncertainties in blob dynamics and background fields affect predictions of $\lambda_q$ using GEMX/CST, a computationally efficient gyrokinetic particle model of scrape-off-layer transport that combines an analytical blob model with equilibrium electric fields and temperature profiles from SOLPS-ITER.
We employ sensitivity-driven dimension-adaptive sparse grids to perform forward uncertainty quantification and global sensitivity analysis with respect to five uncertain inputs: blob amplitude, blob width, blob propagation distance, magnetic-field strength, and radial electric-field strength.
Our results reveal that blob amplitude, blob propagation distance, and magnetic-field strength dominate the variability of $\lambda_q$, whereas the background radial electric field has little influence.
Both the propagated uncertainty and the sensitivity structure are largely preserved across the ion sourcing methods considered.
We further reuse the sparse grid evaluations to construct compact, interpretable regression models for $\lambda_q$.
Among these, a log-quadratic model provides accurate predictions both within and beyond the training domain, even when all three blob parameters simultaneously exceed their upper training bounds.
To assess the potential for further improvements in predictive accuracy, we construct bi-fidelity models by augmenting each regression model with a multiplicative Gaussian process correction.
Overall, our results demonstrate that adaptive sparse grids can simultaneously support uncertainty quantification and global sensitivity analysis while providing the training data for predictive reduced models.
\end{abstract}

\baselineskip 18pt \textwidth6.5in\textheight9in

\maketitle

\section{introduction}

For a tokamak reactor to become a viable economic electrical power source, one must be able to produce a continuous burning plasma and handle the high energy flux entering the scrape-off layer (SOL) and the eventual heat load on the plasma facing material surfaces. 
The high heat load at the divertor plate is a critical engineering problem as present-day designs approach material power handling limits \cite{A_Herrmann_2002,Eich_2011}. 
To better understand the steady-state power exhaust, a key parameter is the exponential fall-off length of the heat load, $\lambda_q$, which can help characterize the parallel power transport channel, resulting from a combination of radial and parallel transport at the boundary \cite{Krieger_2025}. 
Consequently it is no surprise that turbulent transport in this region plays a central role in determining $\lambda_q$~\cite{Ernst_2024,Myra_2015}.

Although the underlying mechanisms and regions where turbulence is generated within the SOL are not yet completely understood, commonly observed coherent filamentary structures called \emph{blobs} are important in the role of anomalous plasma transport \cite{Dippolito_2011,KRASHENINNIKOV_D’IPPOLITO_MYRA_2008,Myra_2006,Garcia2018}. 
These filaments extend along magnetic field lines and are localized to a few ion gyro-radii perpendicular to the $\mathbf{B}$-field. 
Polarization of charge within the blobs, which can arise due to curvature and grad-B drifts, self-consistently generate electric fields and drive $\mathbf{E}\times\mathbf{B}$ radial motion of the structures themselves and background plasma \cite{Cheng_2023}.

In recent years, the study of the plasma SOL has made many advancements thanks to multiple high-fidelity fluid \cite{Ricci_2012,Dudson_2017} and gyrokinetic \cite{Chang_2009,Chang_2017,MICHELS2021} codes. 
However, to fully capture the scrape-off layer physics, these codes can quickly become computationally expensive, with first-principles gyrokinetic simulations becoming very time-consuming due to electron transit motion timescales and their self-consistent nature, with some simulations running on the timescale of days on parallel architectures~\cite{Gerber_2010}. 
GEMX/CST simplifies this problem by use of a theoretical description of coherent blobby turbulence while also tracking gyrokinetic motion of deuterium ions in an X-point geometry and a stationary electric field from SOLPS-ITER. 
Blobs are introduced at the last closed flux surface (LCFS) and assumed to be in a linear superposition with the background fields. 
Despite GEMX/CST not solving the full Vlasov-Poisson system of equations, calculations of the heat-flux and $\lambda_q$ were found to agree with results in literature~\cite{FENG_2026}.

GEMX/CST is computationally more efficient compared with other edge codes, with average run times taking $\sim$$10$--$15$ minutes on a single GPU.
However, a systematic understanding of its predictions, as those of any other fusion plasma code, requires accounting for and quantifying the inherent uncertainty in the input parameters from the outset, rather than relying solely on deterministic predictions. 
In GEMX/CST, this includes uncertainty in the parameters of the prescribed blobby turbulence model. 
Assessing the robustness of the predicted $\lambda_q$ therefore requires propagating these input uncertainties through the model to characterize the resulting output uncertainty, a task addressed by forward uncertainty quantification (UQ)~\cite{Smith_2024}.
Forward UQ typically computes statistical moments of the quantity of interest (QoI) (here, $\lambda_q$) such as mean and variance.
Global sensitivity analysis (SA) complements forward UQ by quantifying how uncertain inputs and their interactions contribute to the QoI variability. 
These sensitivity measures can guide parameter screening and model simplification, and improve understanding of the model's behavior.
For independent inputs, variance-based SA using Sobol' indices~\cite{SOBOL_2001271,Saltelli_2008} decomposes the QoI variance into contributions from \emph{individual} inputs and their \emph{interactions}, with each contribution expressed as a fraction of the total variance.
However, sampling-based estimation of Sobol' indices can require thousands of model evaluations, making it computationally demanding for expensive plasma models as well as settings with a large number of uncertain inputs. 
Tensor-product sampling can also become computationally prohibitive because of the \emph{curse of dimensionality}: for a fixed number of sampling points per input, the total number of model evaluations grows exponentially with the number of inputs.

To perform UQ and SA efficiently, we employ the sensitivity-driven dimension-adaptive sparse grid method developed in Refs.~\cite{Farcas_JCP_2020,Farcas2022}. 
The method is non-intrusive, requiring only the ability to prescribe input values and evaluate the QoI. 
It's strength is that it exploits structure common in many practical models: often, only a subset of uncertain inputs strongly influences the QoI, and the relative importance of individual inputs and their interactions varies considerably.
Using adaptive refinement based on Sobol'-type sensitivity information, it refines the sparse grid preferentially along the important inputs and interactions thereof. 
At the end of the adaptive procedure, it provides the statistics of the quantity of interest, all Sobol' indices, as well as an interpolation-based reduced model at no additional cost in terms of high-fidelity simulations. 
This approach has been demonstrated in linear gyrokinetic micro-instability analysis~\cite{Farcas_JCP_2020}, for discharge optimization via turbulence suppression by energetic particles~\cite{Farcas_NF_2021} with up to $21$ uncertain parameters for which only $250$ high-fidelity simulations were required, as well as UQ and SA of nonlinear gyrokinetic turbulence simulations in the DIII-D pedestal with eight uncertain inputs at a cost of only 57 simulations~\cite{Farcas2022}. 
Furthermore, this approach was also leveraged to derive reduced model transport models for electron-temperature-gradient-driven turbulence~\cite{Farcas_Merlo_Jenko_2024} as well as to construct low-fidelity models for multi-fidelity UQ in plasma micro-instability simulations~\cite{Ko22}.

In the present paper, we leverage this method to GEMX/CST predictions of $\lambda_q$ with five uncertain inputs: the blob amplitude ($A_b$), blob width ($w_b$), and blob propagation domain ($d_b$), as well as scaling factors of the equilibrium magnetic field ($\eta_B$) and of the SOLPS-ITER electrostatic potential ($\eta_\phi$). 
Our contributions are threefold.
First, we characterize the nontrivial dependence of $\lambda_q$ on the five uncertain inputs and quantify the resulting uncertainty in $\lambda_q$.
Constructing the sparse-grid approximation required a total of $306$ GEMX/CST runs. 
We then used this approximation to compute all $31$ Sobol' indices, obtaining a complete decomposition of the output variance into contributions from individual inputs and their interactions.
Second, we reuse the same GEMX/CST runs to construct compact regression-based reduced models for $\lambda_q$: a scaling law and a log-quadratic extension.
We further investigate multiplicative bi-fidelity corrections based on Gaussian process regression and assess predictive accuracy both within the training domain and in extrapolation, where the sparse-grid interpolant is not intended to be used.
Third, we assess how the particle-source prescription affects the sensitivity structure of $\lambda_q$ by comparing a single particle launch at $t=0$ as done in Ref.~\cite{FENG_2026}, with a more physical continuous particle source achieving a steady-state heat flux. 
This comparison examines whether the importance of individual inputs and their interactions is consistent across the two particle sourcing methods.

The remainder of the paper is organized as follows. 
Section~\ref{GEMX-CST} describes the GEMX/CST code and the analytic blob model. 
Section~\ref{UQ and SA} summarizes the sensitivity-driven sparse grid method. 
Section~\ref{Parameter Scans} presents the uncertainty propagation and Sobol' analysis results for the single-launch source, and Sec.~\ref{Surrogate} constructs and assesses the regression-based reduced models.
Section~\ref{Validation} tests whether a continuous source preserves the resulting sensitivity structure.
Finally, Sec.~\ref{conclusion and discussion} summarizes our findings and provides an outlook.

\section{The GEMX/CST code and the theory-based blob model}
\label{GEMX-CST}

\subsection{Calculation of the heat load width with GEMX/CST}

In this work, we utilize the Gyrokinetic ElectroMagnetic turbulence including X-point (GEMX) simulation with theory based analytic Coherent Structure Transport (CST) model to perform forward UQ and SA on the calculated $\lambda_q$ that originates from uncertainty in our prescribed model inputs, as well as to build compact reduced models. 
We use ion tracer particles together with SOLPS-ITER steady-state solutions for the background electrostatic field and profiles to study plasma transport in the edge layer. 
GEMX/CST has previously obtained the $1/B_p$ scaling of $\lambda_q$ in agreement with the Eich empirical scaling \cite{Eich_2011} and with the Goldston heuristic theory \cite{Goldston_2012}, as discussed in Ref.~\cite{FENG_2026}.
Particle dynamics are characterized by the guiding center equations as described in Appendix~\ref{app:GEMX_particles}.
 
We load deuterium ions as a shifted Maxwellian distribution in $v_\parallel$ with an added $c_s = \sqrt{T_e/m_i}$ towards the outer divertor to account for the plasma pre-sheath acceleration. 
Particles can either be loaded once or constantly sourced in an annulus near the LCFS. 
Here, particle positions are loaded in $\psi \in (0.999,1) \psi_a$, which is a sufficiently thin annulus about the LCFS to effectively model the SOL and ignore transport inside the separatrix which GEMX/CST is not set up to simulate. 
We use the magnetic geometry of DIII-D discharge 184833 at $t = 3600\,\mathrm{ms}$, in the wide-pedestal quiescent H-mode (WPQH-mode) regime~\cite{PhysRevLett.132.235102, Ma_2025}.

\begin{figure}[ht]
    \centering
    \begin{overpic}[scale=0.37]{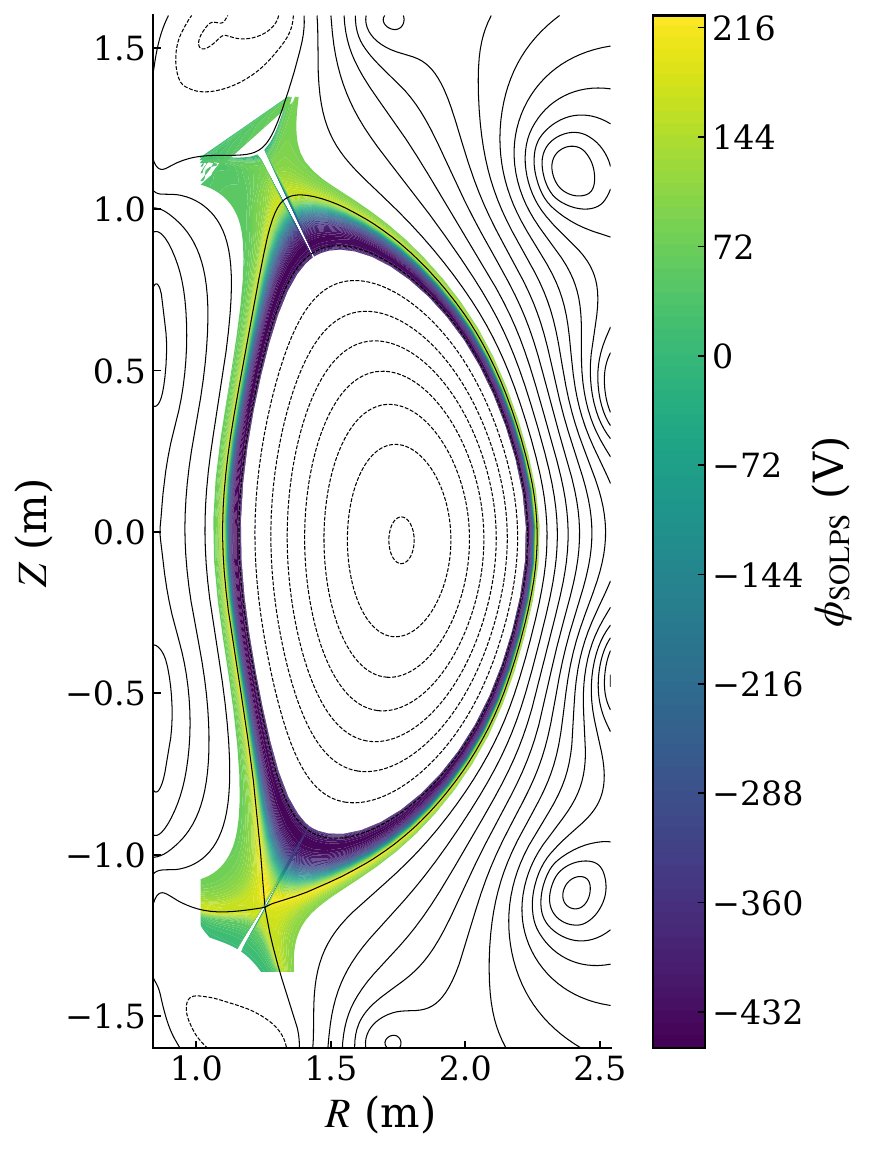}
        \put(1,95){\small\text{(a)}}
    \end{overpic}
    \begin{overpic}[scale=0.37]{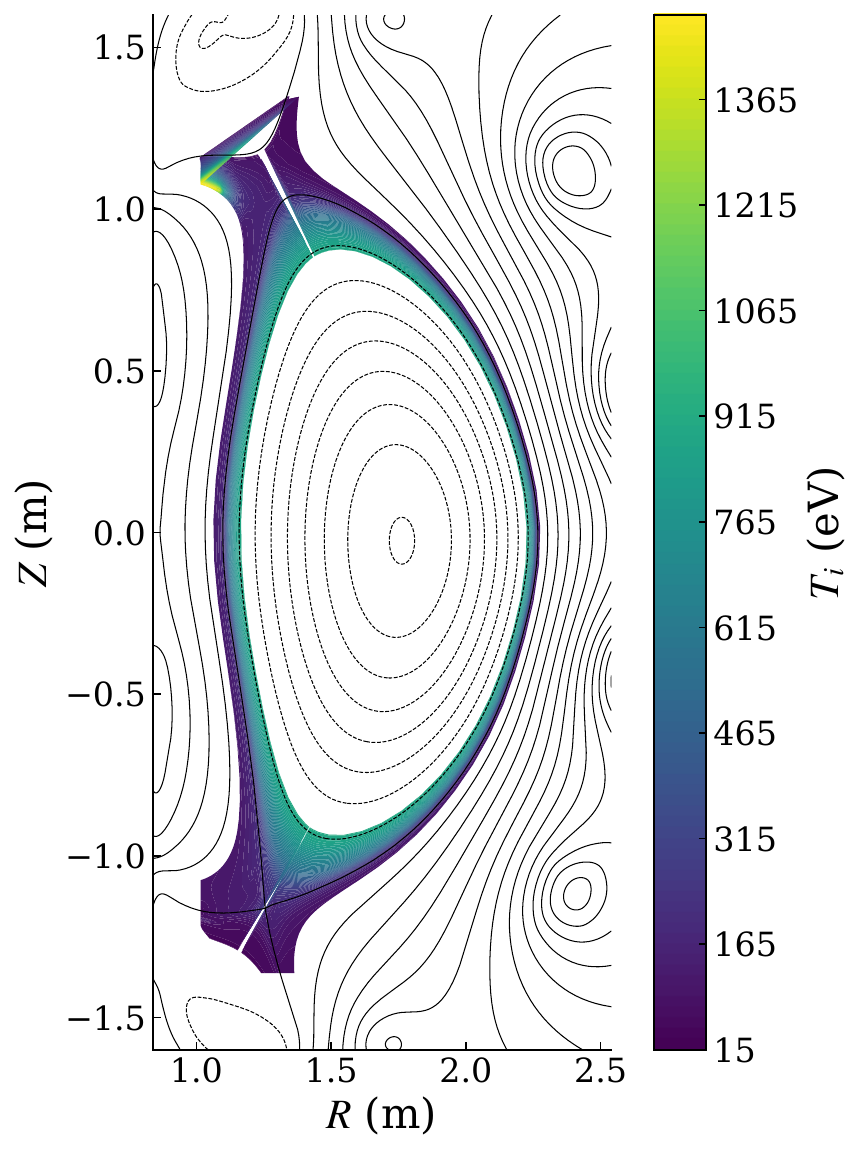}
        \put(1,95){\small\text{(b)}}
    \end{overpic}
    \begin{overpic}[scale=0.37]{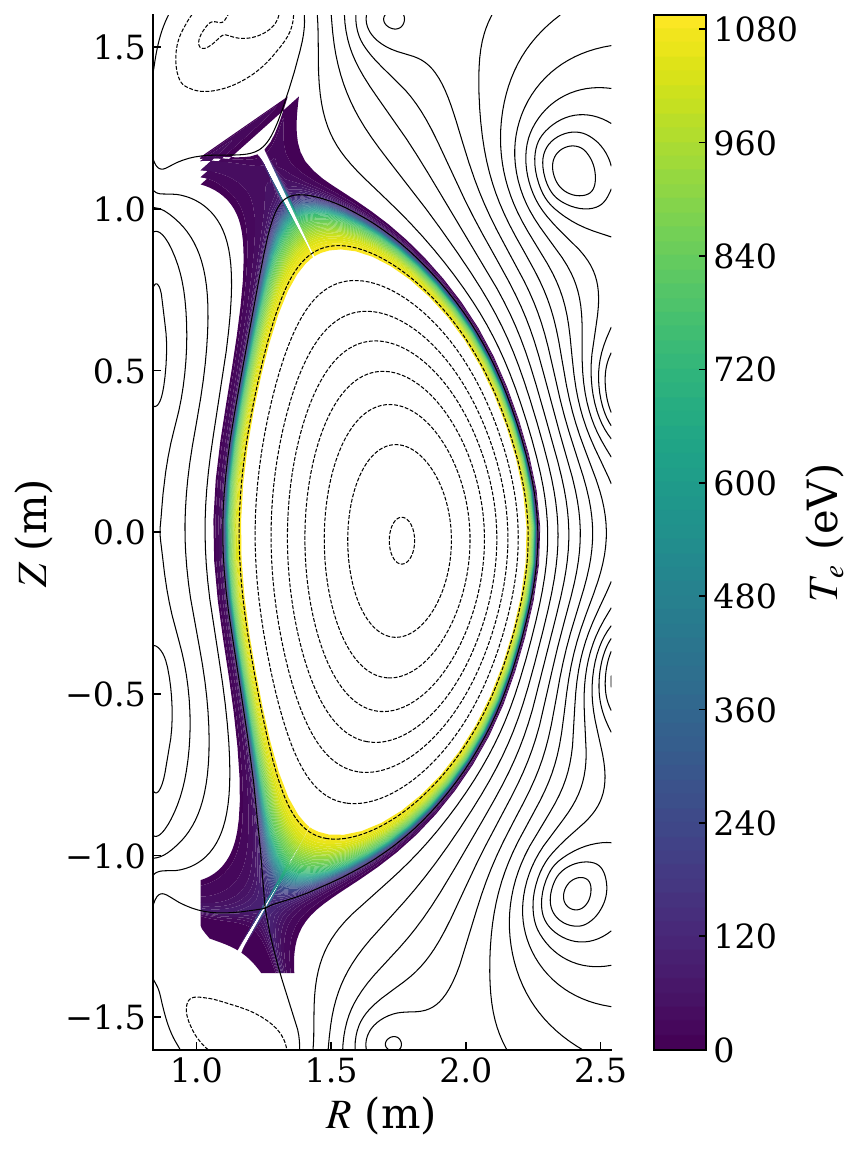}
        \put(1,95){\small\text{(c)}}
    \end{overpic}
    \caption{Contour plots of the (a) electrostatic potential $\phi_\text{SOLPS}$, (b) ion temperature $T_i$, and (c) electron temperature $T_e$ from the SOLPS-ITER solution. Black contour lines are magnetic flux surfaces.}
    \label{fig:solps_profiles}
\end{figure}

In the present paper, the CST model does not self-consistently solve the Poisson equation and instead uses electric field solutions from SOLPS-ITER, see Fig.~\ref{fig:solps_profiles} for the electrostatic potential, ion temperature, and electron temperature profiles.

Particles that reach the divertor plate, defined as a horizontal line at $Z=-1.34$m and $R\in[1.2,1.5]$m, record their energy and position as $\tilde{s}-\tilde{s}_0 = \delta \psi_p / |\nabla \psi_p|$, where $\tilde{s}_0$ is the intersection of the separatrix at the lower divertor plate and $\delta \psi_p$ represents the perpendicular difference of the flux surface where the particle hits the plate relative to $\psi_a$. 
The accumulated heat flux profile is mapped to the outer mid-plane using $s-s_0=\delta \psi/|\nabla \psi_{p,mid}|$ to calculate the heat-flux falloff length, $\lambda_q$, following Eich et al.~\cite{Eich_2013}. 
The heat flux distribution, $q(s)$, is found statistically by summing the energies of particles that hit the divertor plate,

\begin{equation}
\label{eq:histogram}
    q(s)\propto \left [ \sum_j v_j^2\right ]_{s,s+\Delta s}
\end{equation}
where $\Delta s=(s_{\textbf{max}}-s_{\textbf{min}})/N_{\textbf{bins}}$ is the histogram bin size in the radial direction at the outer mid-plane, $N_{\textbf{bins}}=150$ represents the set number of histogram bins for good statistical resolution, and $s_{\textbf{max}}$ and $s_{\textbf{min}}$ are the maximum and minimum radial hit positions determined by the particle distribution. 
The heat load width, $\lambda_q$, is the mean value of $s-s_0$ integrated over the heat flux distribution,
\begin{equation}
    \label{eq:lambda_q}
    \lambda_q = \frac{\int^\infty_{-\infty}(s-s_0)q(s)ds}{\int^\infty_{-\infty}q(s)ds},
\end{equation}
which was shown in Ref.~\cite{FENG_2026} to be equivalent to the $\lambda_q^\text{Eich}$ defined in the Eich fit \cite{Eich_2011,Eich_2013,Makowski_2012}.

\subsection{Theory-based blob turbulence model}

In the double-null configuration considered here, we define blobs to be sheath-connected and interchange-like.
According to the vorticity equation, the electrostatic potential of the blobs reads \cite{Cheng_2023,Myra_2023,Dippolito_2011}
\begin{equation}
    \phi_b = \frac{2}{e}T_e^{1/2}(T_e + T_i)^{1/2} \frac{L_\parallel}{R}\frac{\rho_s}{n_0}\frac{\partial n_b}{\partial Z},
\end{equation}
where $L_\parallel$ is the arc-length of the field connecting both divertor plates, $n_0$, the background plasma density, $\rho_s=m_i c_s/qB$, the ion Larmor radius calculated with the sound speed, and $n_b$, the peak blob density. 
For simplicity, we assume that blobs propagate via the resulting $\mathbf{E}\times\mathbf{B}$ drift from the characteristic charge separation, which is primarily in the outward radial direction. 
Here, blobs are treated as a super imposed density perturbation with
\begin{equation}
    n_b(R,Z,\zeta) = n_{b0} \sum_i \exp{\left [ -\frac{(R-R_{b,i}(l,t))^2}{2w^2_{b}} - \frac{(Z-Z_{b,i}(l,t))^2}{2w^2_{b}} -\frac{(l-l_{b,i}(t))^2}{2\Delta^2_{b}}\right ]},
\end{equation}
where $n_{b0}$ is the density amplitude, $w_{b}$, the Gaussian width of the blob in the poloidal plane which is assumed to be circular. 
Along the field line, $\Delta_{b}$, is the Gaussian width of the blob of arc length $l$ measured from where it crosses the outer mid-plane. 
Moreover, $R_{b,i}(l,t)$ and $Z_{b,i}(l,t)$ are the poloidal position of the blob center for blob $i$. 
Because filaments have very small $k_\parallel$ values and are localized perpendicular to $\mathbf{B}$, blobs are loaded by tracing field lines at every timestep from the blob center. 
For the purposes of this work, at $t=0$, blob centers are loaded at the mid-plane with random toroidal angles. 
The blob radial propagation domain is set by the parameter, $d_b$, which determines how far the blob can propagate before being reset at the separatrix. 
In the presence of blobs, we use convergence of the statistical estimate of $\lambda_q$ as the criterion for reaching a statistical steady state.

\section{Sensitivity-driven dimension-adaptive sparse grids}
\label{UQ and SA}

\subsection{Sparse grid construction and refinement}

For forward UQ and SA, we use the sensitivity-driven dimension-adaptive sparse grid interpolation method of Refs.~\cite{Farcas_JCP_2020,Farcas2022}.
We treat GEMX/CST as a black-box function that maps $d=5$ uncertain inputs $\bm{\theta}$ to the heat-flux falloff length $\lambda_q=f(\bm{\theta})$, expressed in millimeters.
The inputs are independent and modeled probabilistically as uniform random variables with joint density $\pi(\bm{\theta})=\prod_{i=1}^{5}\pi_i(\theta_i)$ on $\Theta=\Theta_1\times\cdots\times\Theta_5$.
The parameter setup is presented in Sec.~\ref{Parameter Scans}.

The approximation has three ingredients: a nested point sequence, a univariate approximation operator (here, interpolation), and a multi-index set that selects the terms in the multivariate approximation.
In each input direction, we use nested Leja 
points~\cite{Narayan_Jakeman_2014}, starting at the interval midpoint, which is the nominal input value in this study.
In our setup, only one extra Leja point is needed as we increase the level.
Let $U_\ell^i$ denote Lagrange interpolation on the first $\ell$ points in direction $i$, with $U_0^i=0$.
For a multi-index $\bm{\ell}=(\ell_1,\ldots,\ell_5) \in \mathbb{N}^5$, the hierarchical surplus and sparse grid interpolant are
\begin{align}
    \Delta_{\bm{\ell}}[f]
    &= \left(\bigotimes_{i=1}^{d}
    \bigl(U_{\ell_i}^i-U_{\ell_i-1}^i\bigr)\right)[f],
    \label{eq:surplus}\\
    U_{\mathcal{L}}[f]
    &= \sum_{\bm{\ell}\in\mathcal{L}}\Delta_{\bm{\ell}}[f].
    \label{eq:sparse_grid}
\end{align}
We require $\mathcal{L}$ to be downward closed, so that it contains the predecessors of every included multi-index.
$\mathcal{L}$ represents the most important ingredient of the approximation since its cardinality determines how many grid points and hence how many GEMX/CST runs we must perform.
Sensitivity-driven refinement constructs $\mathcal{L}$ adaptively based on dimension-adaptivity~\cite{Gerstner_Griebel_2003} such that the input directions and interactions with the largest sensitivities are preferentially refined.

Sensitivity-driven refinement employs the variance contributions associated with individual inputs and their interactions.
The key is to exploit that each surplus has an exact representation in an equivalent tensor-product Legendre basis orthonormal with respect to the input uniform probability density, $\pi$.
We use its coefficients $\Delta c_{\bm{\ell},\mathbf{p}}$ to guide refinement.
For each nonempty subset of inputs $u$, let $\mathcal{J}_u=\{\mathbf{p}:\{i:p_i>0\}=u\}$ collect the polynomial terms that depend on exactly those inputs.
The corresponding component of the surplus variance follows from the Sobol' decomposition~\cite{SOBOL_2001271,SUDRET_2008964},
\begin{equation}
    \Delta\mathrm{Var}^{u}_{\bm{\ell}}
    = \sum_{\mathbf{p}\in\mathcal{J}_u}
    \bigl(\Delta c_{\bm{\ell},\mathbf{p}}\bigr)^2.
    \label{eq:subspace_sobol}
\end{equation}

The refinement process is guided by user-prescribed tolerances $\bm{\mathrm{tol}} \in\mathbb{R}^{31}$, which serve as proxies for the accuracy with which we wish to resolve the effects of individual inputs and their interactions.
Specifically, we assign each candidate multi-index $\bm{\ell}$ a sensitivity score equal to the number of its $2^d-1=31$ variance components that exceed their respective tolerances.
These tolerances apply to unnormalized variance components and therefore have units of $\mathrm{mm}^2$ when $\lambda_q$ is expressed in millimeters.
We refine the candidate with the highest score, breaking ties by selecting the candidate with the largest surplus variance, $\sum_u\Delta\mathrm{Var}^{u}_{\bm{\ell}}$.
We then add its forward neighbors to the multi-index set that preserve downward closure and perform the corresponding GEMX/CST simulations.
Refinement terminates when no candidate has a positive score, a prescribed maximum grid level is reached, or a maximum computational budget is exhausted.

\subsection{Post-processing}

Let $\widehat{\lambda}_q=U_{\mathcal{L}}[f](\bm{\theta})$ denote the final sparse-grid interpolant, with equivalent Legendre coefficients $c_{\mathbf{p}}=\sum_{\bm{\ell}\in\mathcal{L}}\Delta c_{\bm{\ell},\mathbf{p}}$.
By orthonormality, the mean, variance, and Sobol' indices of the interpolant follow directly from these coefficients, without additional GEMX/CST runs.
\begin{equation}
    \mathbb{E}[\lambda_q] = c_{\mathbf{0}},\qquad
    \mathrm{Var}[\lambda_q] = \sum_{\mathbf{p}\neq\mathbf{0}}c^2_{\mathbf{p}},\qquad
    S_u=\frac{1}{\mathrm{Var}[\lambda_q]}\sum_{\mathbf{p}\in\mathcal{J}_u}c^2_{\mathbf{p}},\qquad
    S^T_i=\sum_{u\ni i}S_u.
    \label{eq:uq_sobol}
\end{equation}
The $31$ Sobol' indices $S_u$ are nonnegative and sum to one.
The first-order indices $S_i\equiv S_{\{i\}}$ with $i = 1, 2, \ldots, 5$ measure the effect of each input alone, whereas the total-order indices $S_i^T$ also account for all interactions involving input $i$.
The difference $S_i^T-S_i$ therefore measures how strongly input $i$ is coupled to the other inputs.

Finally, the sparse grid interpolant provides an inexpensive surrogate for $\lambda_q$ within the prescribed bounds of the five uncertain inputs.
In Sec.~\ref{Surrogate}, we investigate the reuse of the sparse grid evaluations to construct compact closed-form models and assess their predictive capabilities in both interpolation and extrapolation regimes.

\section{Uncertainty propagation and sensitivity analysis results}
\label{Parameter Scans}

\subsection{Uncertain inputs and simulation setup}
We now apply the sparse grid method summarized in Sec.~\ref{UQ and SA} to perform forward UQ and SA using the GEMX/CST setup with a single launch of particles at $t=0$. 
We expect the $t=0$ launch method, previously used in Ref.~\cite{FENG_2026}, to be physically reasonable. 
We examine its limitations in Sec.~\ref{Validation}.
As uncertain inputs, we consider the relative scaling of the equilibrium magnetic field $(\eta_B)$ and of the SOLPS-ITER electrostatic potential $(\eta_\phi)$ such that $\mathbf{B}(\mathbf{x},\eta_B) = \eta_B \mathbf{B}_0(\mathbf{x})$ and $\Phi(\mathbf{x},\eta_\phi) = \eta_\phi \Phi_{\mathrm{SOLPS}}(\mathbf{x})$ respectively. 
On top of the background fields, we also consider three blob parameters: blob width $(w_b)$, blob propagation domain $(d_b)$, and blob amplitude, $(A_b)$, such that $A_b =n_{b0}/n_0$ is the ratio of the superimposed blob core density perturbation to the background plasma density.
The QoI is $\lambda_q$.

These five inputs are modeled as mutually independent uniform random variables with the input domains specified in Table~\ref{tab:uq_parameters}. 
We restrict the analysis to nonzero blob amplitudes. 
At zero amplitude, blob-induced transport vanishes, and the quantity of interest becomes independent of $w_b$ and $d_b$, resulting in a degenerate boundary of the parameter domain, which can affect the sensitivity analysis. 
Nominal parameter values are chosen to be representative of experimental observations~\cite{Dippolito_2011,Charidakos_2020}.

For all runs, grid resolution in $(R,Z,\zeta)$ is set as $513\times1025\times4$ respectively. 
For transient launches, the total number of marker deuterium ions loaded at the LCFS is $N_\text{ions}=100{,}000$ at $t=0$ and the total number of blobs is set to $N_\text{blobs} = 10$. 
Per simulation, blobs have identical parameters but are loaded at the LCFS at random toroidal angles once they propagate a distance $d_b$. 
The time step is $dt=1.5\times10^{-7}$s, with the total number of time steps set to $N_\text{timesteps} = 25{,}000$, which is sufficient for the statistical calculation of $\lambda_q$ to converge.

\begin{table}[htbp]
\centering
\caption{Uncertain inputs, modeled as independent uniform random 
variables. The nominal values are the midpoints of the intervals 
and form the first sparse grid parameter.}
\label{tab:uq_parameters}
\begin{tabular*}{\linewidth}{@{\extracolsep{\fill}}cccc}
\hline\hline
Input Parameter & Nominal value & Left uniform bound & Right uniform bound \\
\hline
$w_b$ [cm]       & 1.8   & 0.6 & 3.0 \\
$d_b$ [cm]       & 5.25  & 1.5 & 9.0 \\
$A_b$            & 0.305 & 0.01 & 0.6 \\
$\eta_B$         & 1.0   & 0.5 & 1.5 \\
$\eta_\phi$      & 1.0   & 0.5 & 1.5 \\
\hline\hline
\end{tabular*}
\end{table}

\subsection{Sensitivity-driven adaptive procedure}

To obtain accurate estimates of the statistical moments and Sobol' indices, we set the sensitivity-driven refinement tolerances $\bm{\mathrm{tol}}$ to $10^{-4} ~\text{mm}^2$.
Constructing the adaptive sparse grid required a total of $N_{\mathrm{tr}}=306$ GEMX/CST runs, and the final grid had a maximum level of $10$.
A static sparse grid at the same maximum level would contain $2{,}002$ points, and a full tensor grid with $10$ points per input would contain $10^5$ points.

\begin{figure}[htbp]
    \centering
    \includegraphics[width=0.75\linewidth]{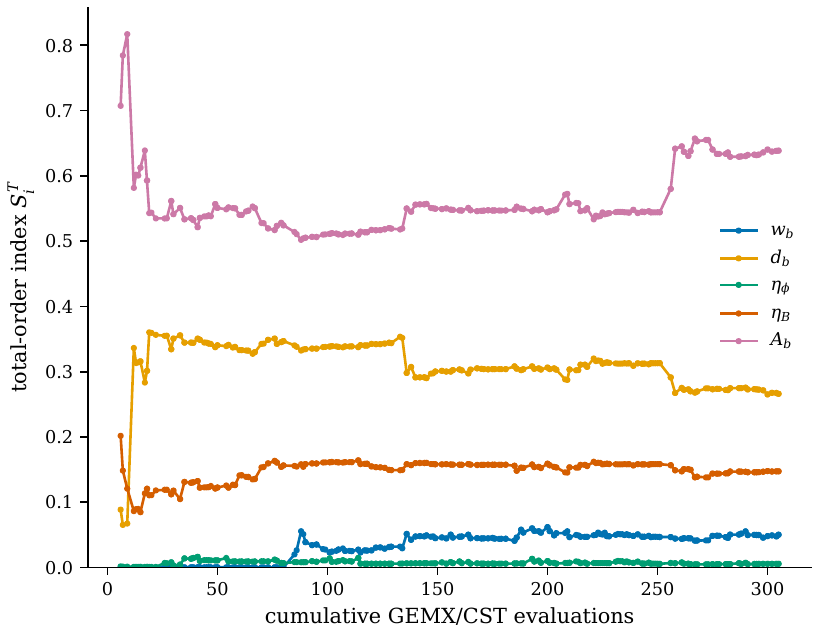}
    \caption{Convergence of the total-order Sobol' indices $(S^T_i)$ versus the number of GEMX/CST runs for the five inputs.}
    \label{Total_Order_Sobol_Convergence}
\end{figure}

To illustrate how the sensitivity estimates evolve during adaptive refinement, Fig.~\ref{Total_Order_Sobol_Convergence} plots the total-order Sobol' indices as a function of the cumulative number of GEMX/CST runs.
The ranking of the five inputs stabilizes after approximately $90$ runs, allowing the dominant inputs to be identified relatively early in the refinement process.
Beyond this point, the indices for $A_b$ and $d_b$ continue to change more significantly before stabilizing, whereas those for the other three inputs remain nearly constant.
Thus, although the dominant inputs can be identified early on, further refinement is needed to quantify their total effects accurately.
Since each GEMX/CST run estimates $\lambda_q$ using a finite number of markers, the resulting values are subject to sampling scatter, estimated at 1--2\% in Sec.~\ref{Surrogate}.

At the end of the adaptive procedure, we use Eq.~\eqref{eq:uq_sobol} to estimate the mean and standard deviation of $\lambda_q$ as $5.088\,\mathrm{mm}$ and $2.468\,\mathrm{mm}$, respectively.
The corresponding coefficient of variation, defined as the ratio of the standard deviation to the mean, is $\mathrm{CV}[\lambda_q] = \sqrt{\mathrm{Var}[\lambda_q]}/\mathbb{E}[\lambda_q] \approx 48.51\%$.

\subsection{Global sensitivity analysis results}
\begin{figure}
    \centering
    \includegraphics[width=0.6\linewidth]{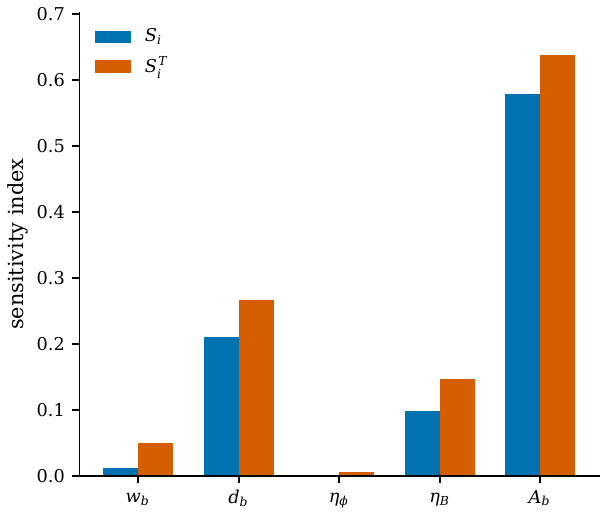}
    \caption{First-order $(S_i)$ and total-order $(S^T_i)$ Sobol' indices of $\lambda_q$ for all inputs.}
    \label{first_vs_total_sobol}
\end{figure}

Figure~\ref{first_vs_total_sobol} and Table~\ref{tab:Sobol Values} compare the first- and total-order sensitivity indices of all inputs. 
We also compute interaction gaps as $(S^T_i - S_i)/S^T_i$, representing the fraction of the total effect of input $i$ that arises from interactions with other inputs. 
The sum of the first-order indices, $\sum_{i=1}^5 S_i$, amounts to approximately 90\% of the variance of $\lambda_q$, which implies that the response is predominantly additive over the prescribed domain. 
The remaining 10\% is distributed unevenly among the input interactions. 
Both $w_b$ and $\eta_\phi$ contribute mainly through interactions, with interaction gaps of approximately 76\% and 91\%, but their total effects are small ($S^T_i\leq0.051$). 
Blob amplitude acts mostly additively in relative terms (interaction gap of 9.27\%); in absolute terms, however, its interaction difference $S^T_{A_b}-S_{A_b}=0.059$, is the largest of all inputs and comparable to the interaction gap of $d_b$ (i.e., 0.056).
Blob amplitude, the blob propagation domain, and the scaling of the equilibrium magnetic field are the largest contributors, with respective total order indices of $S_{A_b}^T = 0.639$, $S_{d_b}^T = 0.266$, and $S_{\eta_B}^T = 0.147$. 

\begin{table}[htbp]
\centering
\caption{First-order $(S_i)$ and total-order $(S^T_i)$ Sobol' indices of $\lambda_q$, with the corresponding interaction gaps, $(S^T_i-S_i)/S^T_i$.}
\label{tab:Sobol Values}
\begin{tabular*}{\linewidth}{@{\extracolsep{\fill}}cccc}
\hline\hline
Input Parameter & $S^T_i$ & $S_i$ & Interaction Gap [\%] \\
\hline
$w_b$        & 0.0502 & 0.0121 & 75.90 \\
$A_b$        & 0.6386 & 0.5794 & 9.27 \\
$d_b$        & 0.2661 & 0.2101 & 21.04 \\
$\eta_B$     & 0.1474 & 0.0990 & 32.84 \\
$\eta_\phi$  & 0.0056 & 0.0005 & 91.07 \\
\hline\hline
\end{tabular*}
\end{table}

Three of the five inputs have a significant first-order effect, whereas $\eta_\phi$ has a nearly negligible Sobol' index of $S_{\eta_\phi} = 0.0005$. 
It has been previously found in \cite{FENG_2026} that the SOLPS-ITER electrostatic potential solution formed a secondary peak in the heat-flux profile, $q(s)$, implying that sensitivity to $q(s)$ is not carried in the corresponding $\lambda_q$.

\begin{figure}
    \centering
    \includegraphics[width=0.55\linewidth]{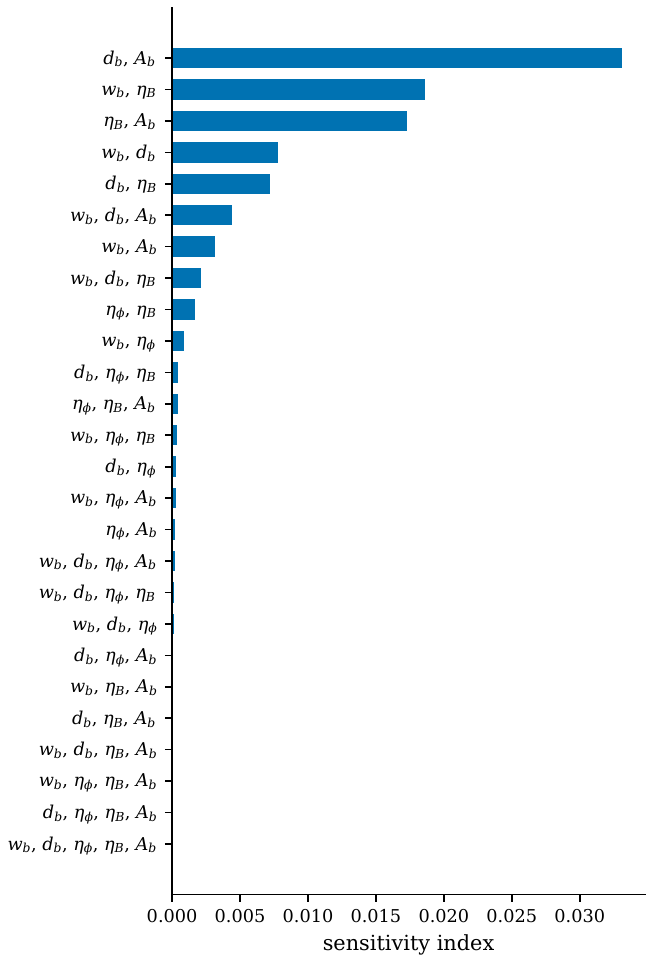}
    \caption{Interaction order Sobol' indices between listed parameters.}
    \label{interaction_indices}
\end{figure}

Figure~\ref{interaction_indices} shows all $26$ Sobol' interaction indices.
The pronounced anisotropy of the interaction structure supports our choice of sensitivity-driven sparse grids, which preferentially refine the input directions and interactions that contribute most to the variance of $\lambda_q$.
After the three largest first-order contributions, from $A_b$, $d_b$, and $\eta_B$, the next largest indices are the pairwise interactions $S_{d_b,A_b}$, $S_{w_b,\eta_B}$, and $S_{\eta_B,A_b}$, all of which exceed the first-order index of $w_b$, as shown in Fig.~\ref{fig:largest_indices_comp}. 
The contribution of $\eta_\phi$ arises almost entirely from interactions with other inputs. 
The third-order interaction among the three blob parameters, $S_{w_b,d_b,A_b}$, is among the ten largest indices, whereas fourth- and fifth-order interactions are negligible, the largest being $S_{w_b,d_b,\eta_\phi,A_b}$ and $S_{w_b,d_b,\eta_\phi,\eta_B}$. 
Note that the Sobol' indices reported here decompose the variance of $\lambda_q$ on its original scale.
The resulting interaction structure depends on the choice of output representation.
For example, a multiplicative dependence of the form $\lambda_q\propto d_b^\alpha A_b^\beta$ gives rise to a nonzero second-order interaction between $d_b$ and $A_b$, whereas $\log\lambda_q$ depends additively on $\log d_b$ and $\log A_b$.
This observation is relevant to the construction of the regression-based reduced models in Sec.~\ref{Surrogate}.

The sensitivity patterns revealed by the Sobol' decomposition are qualitatively consistent with the blob dynamics prescribed in GEMX/CST.
This agreement can be understood by considering how the uncertain inputs influence the number of blob--particle encounters.
In particular, the effective blob reset frequency near the LCFS is determined by the $\mathbf{E}\times\mathbf{B}$ drift of the blobs induced by their respective polarization fields,
\begin{equation}
\label{eq:renewal_frequency}
    f_b \sim \frac{|\hat{b}\times(\nabla \phi_b + \eta_\phi \nabla \Phi_{\text{SOLPS}})|}{d_b \eta_B B}\,.
\end{equation}

\begin{figure}[ht]
    \centering
    \begin{overpic}[width=0.45\linewidth]{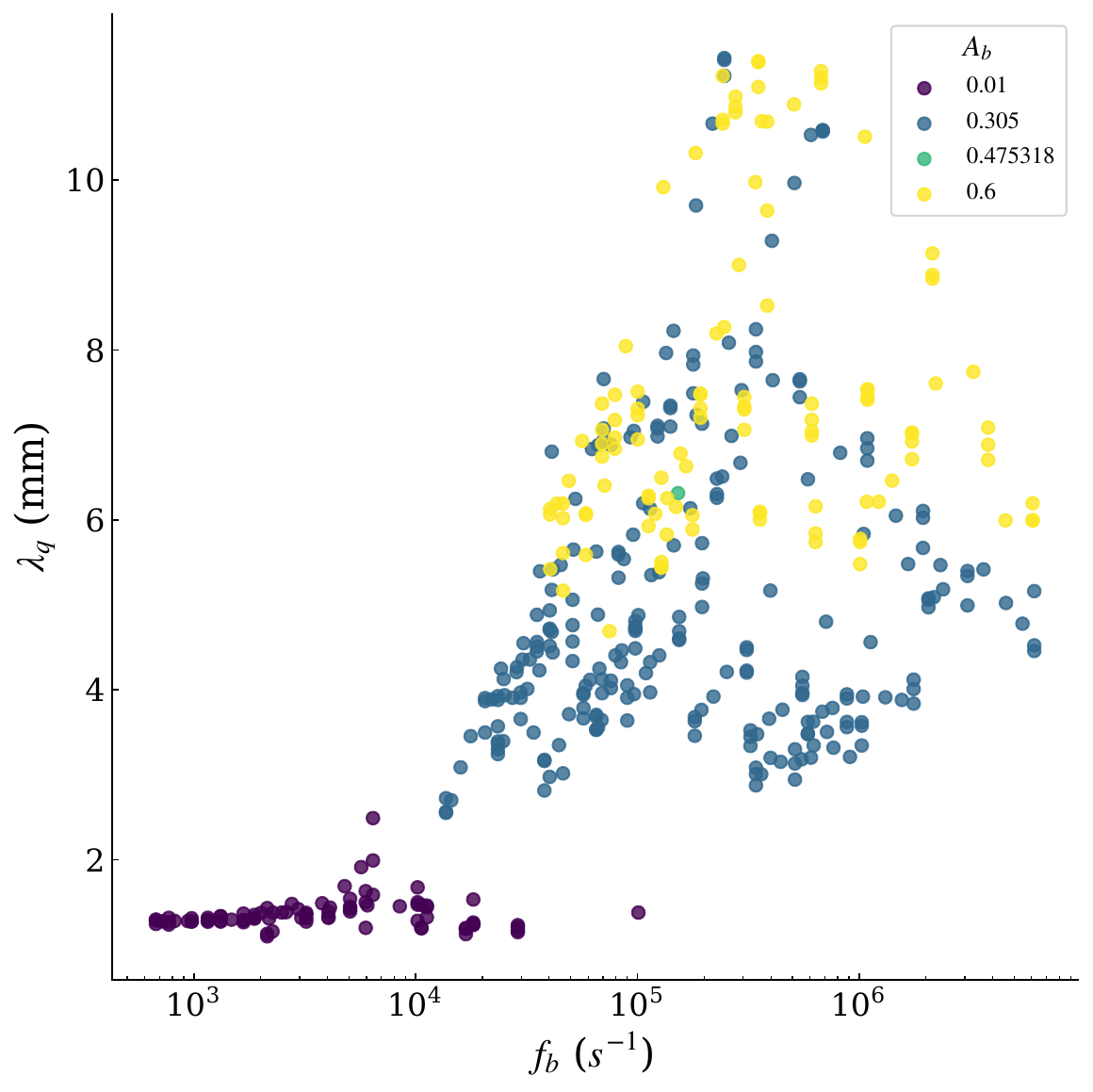}
        \put(2,95){\small\text{(a)}}
    \end{overpic}
    \hfill
    \begin{overpic}[width=0.45\linewidth]{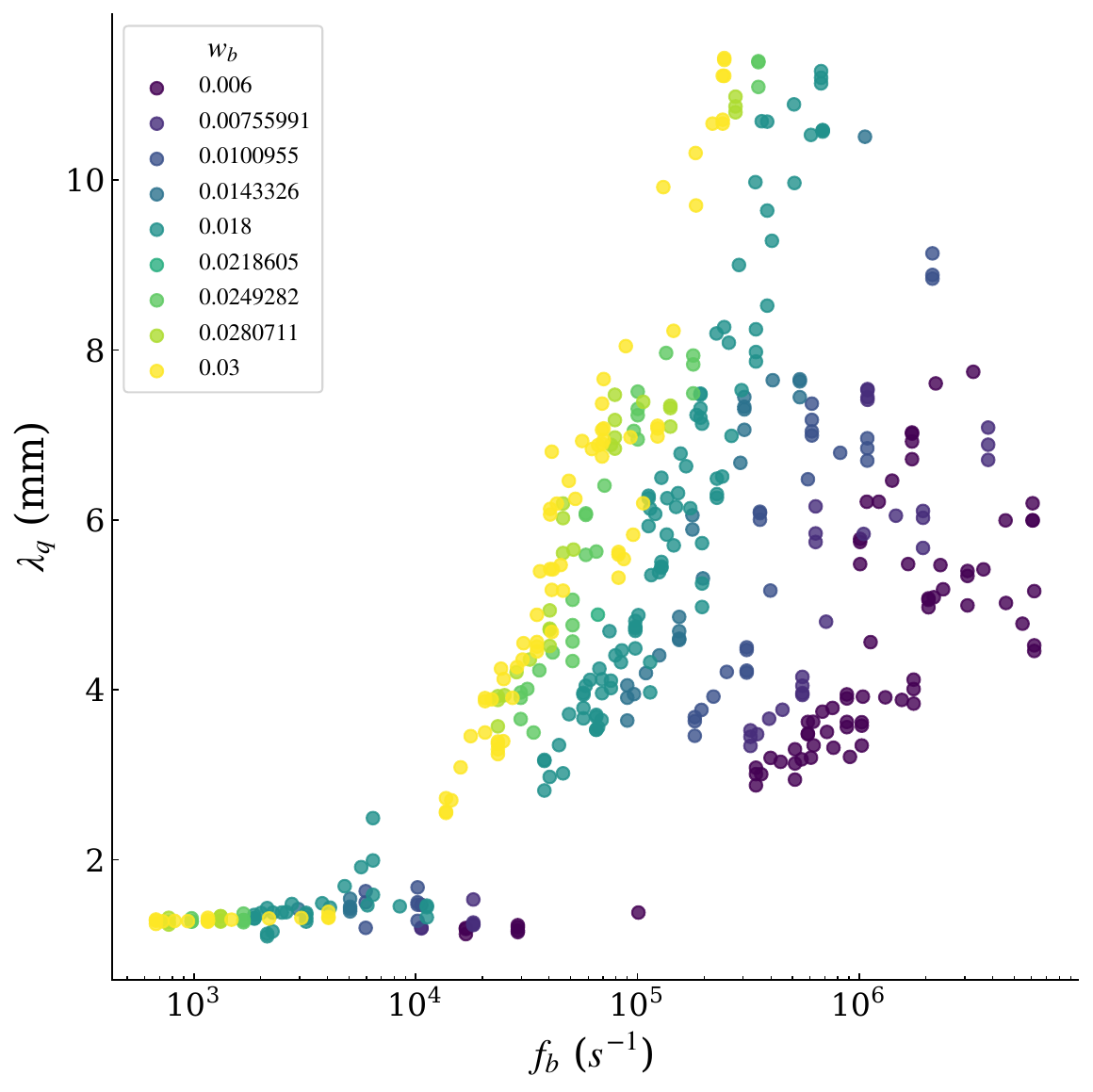}
        \put(2,95){\small\text{(b)}}
    \end{overpic}
    \par\vspace{0.2cm}
    \begin{overpic}[width=0.45\linewidth]{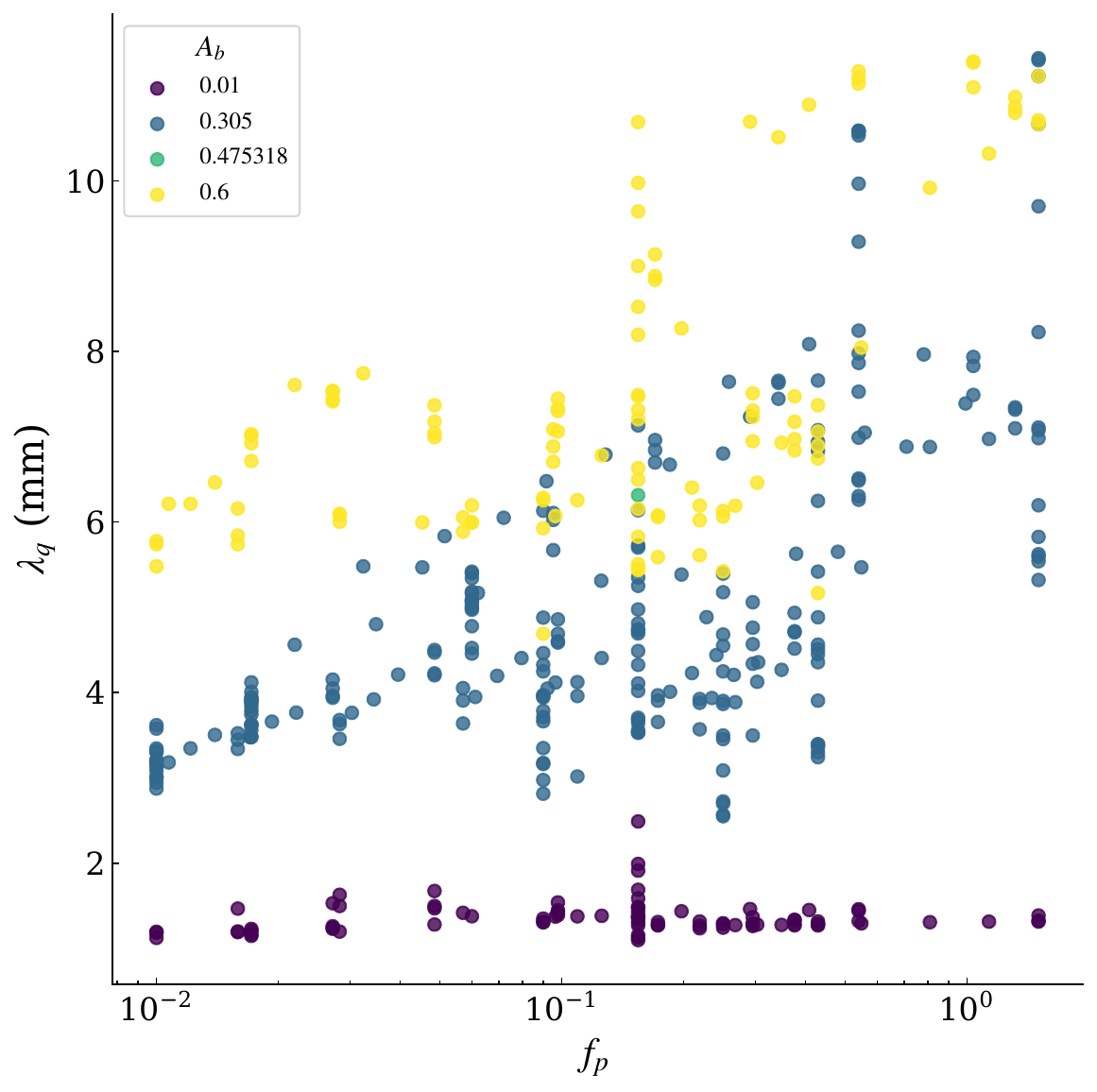}
        \put(2,95){\small\text{(c)}}
    \end{overpic}
    \hfill
    \begin{overpic}[width=0.45\linewidth]{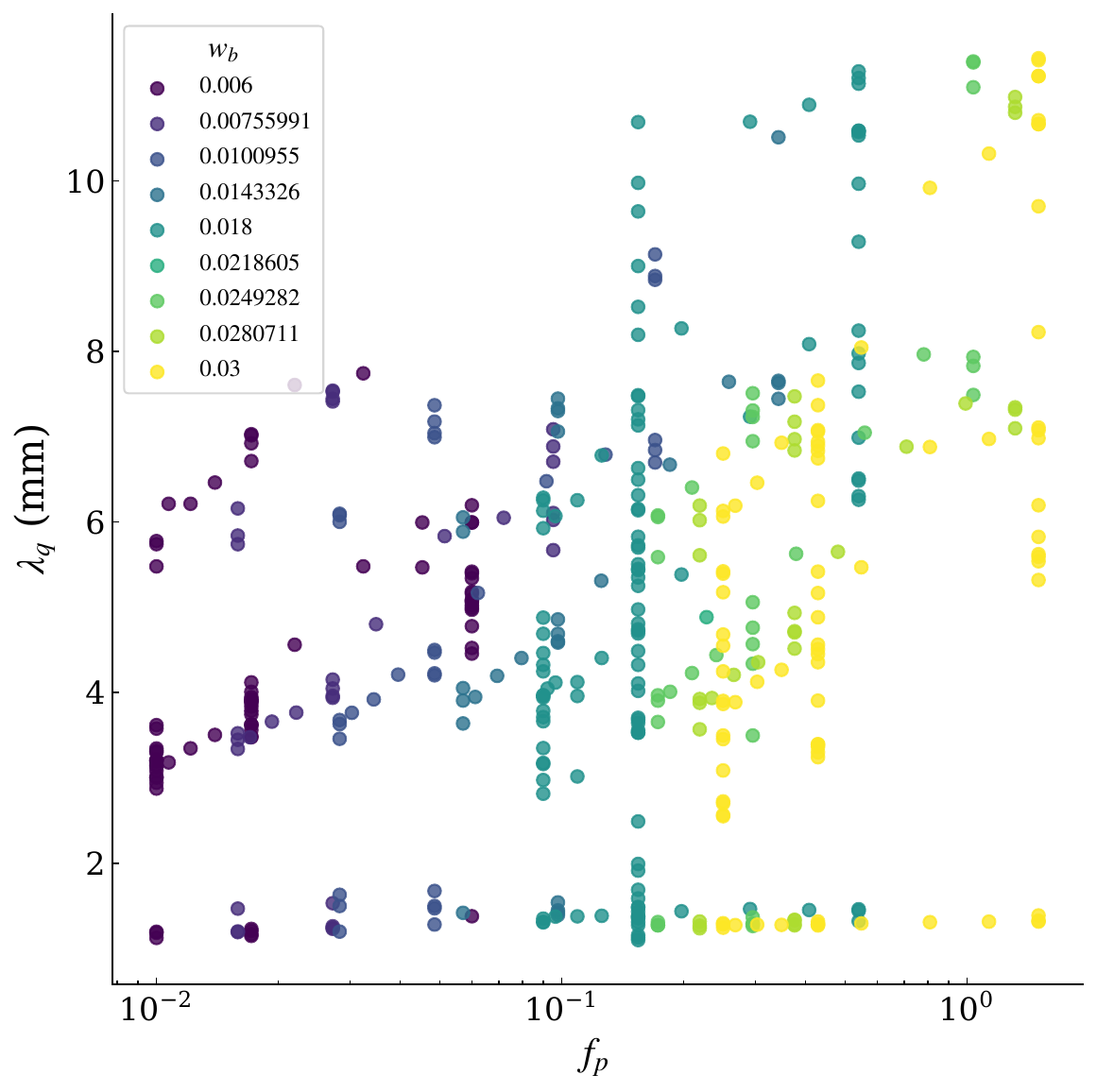}
        \put(2,95){\small\text{(d)}}
    \end{overpic}
    \caption{$\lambda_q$ versus blob renewal frequency $f_b$ colored by (a) blob amplitude and (b) blob width, and versus packing fraction $f_p$ colored by (c) blob amplitude and (d) blob width.}
    \label{fig:frequency_and_packingfrac}
\end{figure}

Ref.~\cite{Dippolito_2011} estimates the global blob generation rate on the order of $10^6$ $\mathrm{s}^{-1}$ and the local blob-generating turbulence frequency of $10^4$ $\mathrm{s}^{-1}$ in Alcator C-Mod. 
The effective blob renewal frequencies obtained with GEMX/CST can therefore be compared with these characteristic SOL turbulence timescales as an order of magnitude consistency check when comparing to particle transit timescales; see Fig.~\ref{fig:frequency_and_packingfrac} for frequency values. 
Similarly, the nominal area covered by blobs normalized by the total poloidal SOL surface area can be measured with the packing fraction~\cite{FENG_2026},

\begin{equation}
\label{eq:packing_fraction}
    f_p \approx N_\text{blobs}N_\text{turns} \frac{4w_b^2}{d_bL_\text{SOL}}, 
\end{equation}
where $N_\text{turns}$ is the number of times the field-aligned extended blob crosses the toroidal plane and $L_\text{SOL}$ is the arc length of the last closed flux surface in the R-Z plane connecting the two X-points. 
It should be noted that in our prescribed parameter domain, $f_p > 1$ for large values of blob width and small values of propagation domain, indicating overlap of blobs. 
The renewal frequency and packing fraction characterize the temporal renewal and spatial occupancy of coherent structures, respectively, and therefore provide complementary measures for interpreting blob-induced cross-field transport.

This relationship is depicted in Fig.~\ref{fig:frequency_and_packingfrac}, where $\lambda_q$, calculated from grid selected points inside the parameter domain, is plotted against the blob reset frequency and packing fraction, where $B$ and $\Phi_\mathrm{SOLPS}$ are chosen to be at the LCFS at the outer mid-plane, $N_\text{turns} = 2$, and $L_\text{SOL} = 3.2$m. 
Here, validation of the Sobol' decomposition is seen with variation in blob amplitude corresponding to large variation in $\lambda_q$, while variation in the blob width shows little variation in $\lambda_q$ despite producing shifts in the relationship along the frequency and packing fraction axes. 

The sensitivity to the magnetic field scaling, $\eta_B$, is qualitatively consistent with the strong magnetic field dependence of the experimentally observed divertor heat-flux fall-off length \cite{Eich_2011}. 
However, the uniform magnetic field scaling considered here also modifies the particle drift velocities while preserving the field-line geometry. 
The observed sensitivity therefore reflects the combined response of the GEMX/CST transport dynamics, and should not be interpreted as a direct reproduction of the empirical Eich scaling of $B_p^{-1}$ from Ref.~\cite{FENG_2026}.  

\section{Deriving compact regression reduced models}
\label{Surrogate}

While the Sobol' indices quantify the relative contributions of individual inputs and their interactions to the variance of $\lambda_q$, they do not directly reveal the functional dependence of $\lambda_q$ on these inputs.
From a physical standpoint, it is also of interest to identify the underlying scaling relationships and investigate whether they persist beyond the parameter ranges considered in the sensitivity analysis.

To this end, we reuse the sparse grid evaluations to construct compact, interpretable regression-based reduced models for $\lambda_q$ as a function of the five uncertain inputs listed in Table~\ref{tab:uq_parameters}, following an approach similar to that of Ref.~\cite{Farcas_Merlo_Jenko_2024}.
We assess the predictive accuracy of these models both within the prescribed parameter bounds (interpolation) and beyond them (extrapolation), where the sparse grid interpolant is unreliable.

Motivated by the nontrivial dependence of $\lambda_q$ on the five input parameters observed in Sec.~\ref{Parameter Scans}, we consider three regression models.
We start with a conventional scaling law and introduce log-quadratic and log-cubic extensions that allow the effective scaling exponents to vary across the parameter space.
To investigate whether the predictive accuracy of these three baseline models can be further improved, we also construct bi-fidelity models by augmenting each baseline with a multiplicative Gaussian process (GP) correction.
All six models are trained using the same $N_{\mathrm{tr}}=306$ GEMX/CST evaluations generated during the sparse grid construction for forward UQ and SA.

\subsection{Parameters and evaluation sets}

All reduced models in this section take the five physical parameters defined in Sec.~\ref{Parameter Scans} directly as inputs.
We collect these parameters in the input vector
\begin{equation}
    \bm{\theta} = (w_b,d_b,\eta_\phi,\eta_B,A_b).
\end{equation}
The training domain is defined by the parameter bounds $w_b\in[0.6,3.0]\,\mathrm{cm}$, $d_b\in[1.5,9.0]\,\mathrm{cm}$, $\eta_\phi,\eta_B\in[0.5,1.5]$, and $A_b\in[0.01,0.6]$.
We denote the width of the training interval for the $j$th input by $\Delta_j$.

We evaluate the predictive accuracy of the derived reduced models using two test sets generated via Latin hypercube sampling, comprising $60$ points within the training domain (interpolation) and $30$ points outside it (extrapolation).
At each extrapolation point, the three parameters associated with the analytical blob model, $w_b$, $d_b$, and $A_b$, simultaneously exceed their respective upper training bounds, while $\eta_\phi$ and $\eta_B$ remain within their training intervals.
The extrapolation set extends up to $w_b=3.6\,\mathrm{cm}$, $d_b=10.8\,\mathrm{cm}$, and $A_b=0.72$, corresponding to excursions beyond the upper training bounds of approximately $25.0\%$, $23.7\%$, and $19.9\%$ of the respective training interval widths $\Delta_j$.

For a test set of size $M$, let $\bm{y}=(y_1,\ldots,y_M)\in\mathbb{R}^M$ denote the GEMX/CST reference values of $\lambda_q$ and $\widehat{\bm{y}}\in\mathbb{R}^M$ the corresponding reduced model predictions.
We quantify predictive accuracy using the root-mean-square error (RMSE) and the relative $\ell_2$ error, defined as
\begin{equation}
    \mathrm{RMSE}
    =\left[\frac{1}{M}\sum_{i=1}^{M}
    (\widehat{y}_i-y_i)^2\right]^{1/2},
    \qquad
    E_{\mathrm{rel}}
    =\frac{\|\widehat{\bm{y}}-\bm{y}\|_2}
    {\|\bm{y}\|_2}.
    \label{eq:reduced model_errors}
\end{equation}
The RMSE is expressed in millimeters, whereas $E_{\mathrm{rel}}$ is dimensionless.

\subsection{Compact regression baselines}

We normalize each of the five inputs in Table~\ref{tab:uq_parameters} by its nominal value $\theta_j^c$, the midpoint of its training interval.
Our first baseline is the six-coefficient scaling law
\begin{equation}
\begin{aligned}
    \hat{\lambda}_q^{\mathrm{scal}}(\bm{\theta})
    &= C_\star
    \left(\frac{w_b}{1.8\,\mathrm{cm}}\right)^{0.12325}
    \left(\frac{d_b}{5.25\,\mathrm{cm}}\right)^{-0.29028}
    \\
    &\quad{}\times
    \eta_\phi^{-0.01712}\eta_B^{-0.39071}
    \left(\frac{A_b}{0.305}\right)^{0.38025},
\end{aligned}
\label{eq:reduced model_power_law}
\end{equation}
where $C_\star=4.84080\,\mathrm{mm}$ is the predicted value of $\lambda_q$ at the nominal inputs.
For all three baselines, we fit the coefficients by unregularized linear least squares in logarithmic coordinates, minimizing
$\sum_i [\ln(y_i/\hat{\lambda}_q(\bm{\theta}^{(i)}))]^2$
over the observations used for fitting.
Here $y_i$ is the GEMX/CST value of $\lambda_q$ at $\bm{\theta}^{(i)}$.

The scaling law is multiplicatively separable and has constant logarithmic sensitivities.
To allow these sensitivities to vary across the parameter domain, we introduce a second baseline that includes quadratic terms in the logarithmic coordinates $u_j=\ln(\theta_j/\theta_j^c)$.
With the indices ordered as $(w,d,\phi,B,A)$, the log-quadratic model reads
\begin{equation}
    \ln\left(\frac{\hat{\lambda}_q^{\mathrm{lq}}(\bm{\theta})}{C}\right)
    =\sum_j a_j u_j
    +\sum_{(j,k)\in\mathcal{S}}b_{jk}\,u_j u_k,
    \label{eq:reduced model_logquad}
\end{equation}
where $C>0$ is the prediction of this model at the nominal inputs.
The set $\mathcal{S}$ selects from five squared terms ($j=k$) and ten distinct cross terms ($j<k$).
The predicted $\lambda_q$ is positive by construction.
Setting all $b_{jk}$ to zero recovers the functional form of the scaling law~\eqref{eq:reduced model_power_law}.

The local scaling exponents of the log-quadratic model are
\begin{equation}
    p_j(\bm{\theta})
    =\frac{\partial}{\partial u_j}
    \ln\left(\frac{\hat{\lambda}_q^{\mathrm{lq}}(\bm{\theta})}{C}\right)
    =a_j+2b_{jj}u_j+\sum_{k\neq j}b_{jk}u_k,
    \label{eq:reduced model_local_exponent}
\end{equation}
where $b_{jk}=b_{kj}$ and the coefficients of omitted terms are zero.
These exponents equal $a_j$ at the nominal point and vary affinely with the logarithmic terms.
Squared terms allow each exponent to vary with its own input, while cross terms allow it to vary with other inputs.

To test whether increasing the polynomial degree further improves predictive accuracy, we introduce a third baseline, the log-cubic model $\hat{\lambda}_q^{\mathrm{lc}}$.
It extends the candidate set in Eq.~\eqref{eq:reduced model_logquad} to include the $35$ distinct cubic terms $u_j u_k u_\ell$ with $j\leq k\leq\ell$.

We select the terms in each extension separately by forward stepwise selection using only the $N_{\mathrm{tr}}=306$ training simulations.
Starting from the scaling law, we evaluate each possible single-term addition, refitting all coefficients, and retain the addition that yields the smallest cross-validation error.
We continue until all candidate terms have been included and select the model with the lowest error along the resulting sequence.
For the log-quadratic model, the sequence comprises $16$ nested models with $6$ to $21$ coefficients.
For the log-cubic model, we select from all $15$ quadratic and $35$ cubic terms.

We repeat five-fold cross-validation with three random partitions of the training data.
For each partition, we fit the model on four folds and predict $\lambda_q$ on the remaining fold, rotating through the folds so that each simulation is held out once.
We pool the $3N_{\mathrm{tr}}$ held-out predictions and compute the relative $\ell_2$ error in Eq.~\eqref{eq:reduced model_errors} against the corresponding GEMX/CST values of $\lambda_q$ in millimeters.
Adding terms cannot increase the training sum of squared logarithmic residuals, but it can increase the cross-validation error.

For the log-quadratic model, the first four terms selected, $u_A^2$, $u_wu_B$, $u_wu_d$, and $u_w^2$, reduce the relative cross-validation error from $16.2\%$ for the scaling law to approximately $9.5\%$.
The error reaches a minimum of $8.9\%$ after seven further additions and rises to $9.6\%$ for the full log-quadratic model.
The selected model retains $11$ of the $15$ quadratic terms, omitting $u_wu_\phi$, $u_du_B$, $u_du_A$, and $u_Bu_A$.
Table~\ref{tab:logquad_coefficients} lists the resulting $17$ coefficients.
The selected log-cubic model retains $27$ of the $50$ candidate terms and has $33$ coefficients.

\begin{table}[htbp]
\centering
\caption{Fitted coefficients of the log-quadratic model in Eq.~\eqref{eq:reduced model_logquad}.
The prefactor $C$ is given in millimeters. All other coefficients are dimensionless.}
\label{tab:logquad_coefficients}
\begin{tabular*}{\linewidth}{@{\extracolsep{\fill}}lrlrlr@{}}
\hline\hline
\multicolumn{2}{c}{Prefactor and linear terms} &
\multicolumn{2}{c}{Squared terms} &
\multicolumn{2}{c}{Cross terms} \\
\hline
$C$      & $4.947$              & $u_w^2$    & $-0.1803$  & $u_wu_d$    & $-0.08655$ \\
$u_w$    & $8.2\times10^{-5}$  & $u_d^2$    & $-0.03042$ & $u_wu_B$    & $-0.3969$  \\
$u_d$    & $-0.3398$            & $u_\phi^2$ & $-0.07153$ & $u_wu_A$    & $0.03055$  \\
$u_\phi$ & $-0.05246$           & $u_B^2$    & $-0.2252$  & $u_du_\phi$ & $-0.04049$ \\
$u_B$    & $-0.5311$            & $u_A^2$    & $0.06623$  & $u_\phi u_B$ & $0.1895$  \\
$u_A$    & $0.5879$             &            &            & $u_\phi u_A$ & $-0.01287$ \\
\hline\hline
\end{tabular*}
\end{table}

Evaluating Eq.~\eqref{eq:reduced model_local_exponent} at the $306$ training points gives local exponents ranging from $-1.05$ to $0.29$ for $\eta_B$ and from $-0.39$ to $0.78$ for $w_b$.
The fitted log-quadratic model thus predicts sign changes in both exponents, a behavior that a scaling law with constant exponents cannot capture.
The coefficient $b_{wB}=-0.3969$ implies that increasing $w_b$ decreases $p_B$ and increasing $\eta_B$ decreases $p_w$, with the remaining inputs fixed in each case.
For example, with all inputs except $\eta_B$ at their nominal values, increasing $\eta_B$ from $0.5$ to $1.5$ changes $p_w$ from $0.275$ to $-0.161$.
Thus, for the same small increase in $w_b$ about its nominal value, the model predicts an increase in $\lambda_q$ at $\eta_B=0.5$ and a decrease at $\eta_B=1.5$.
Varying $A_b$ from $0.01$ to $0.6$ with the other inputs at their nominal values increases $p_A$ from $0.135$ to $0.678$.
These ranges describe how the fitted sensitivities vary with the inputs and should be distinguished from uncertainties in the fitted coefficients.

\begin{figure}[ht]
    \centering
    \begin{overpic}[width=0.45\linewidth]{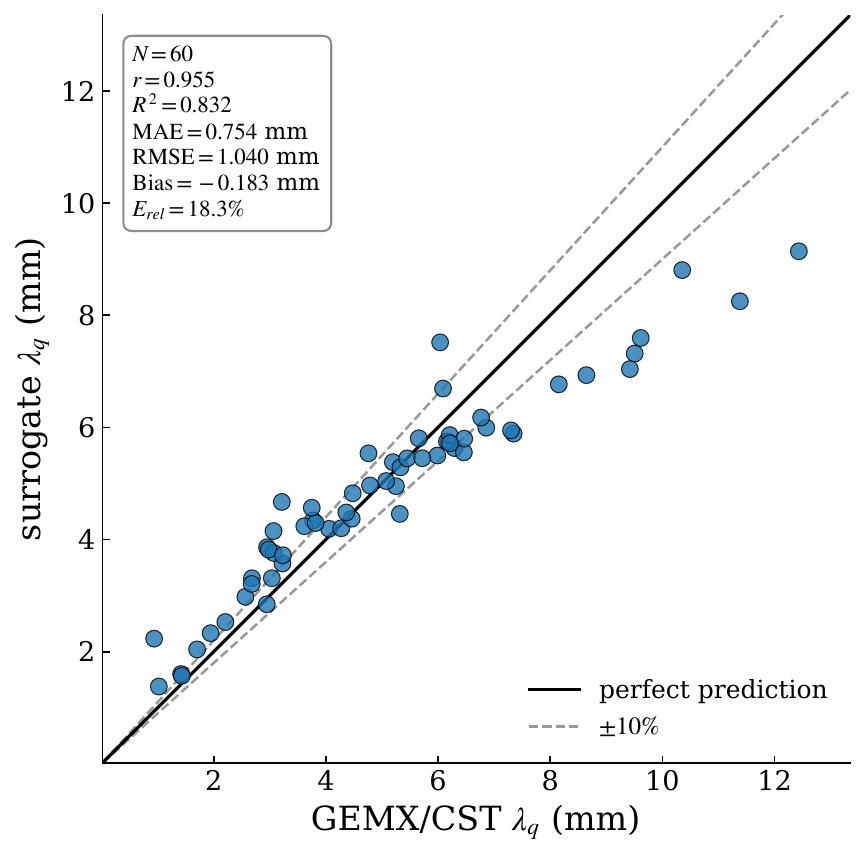}
        \put(2,95){\small\text{(a)}}
    \end{overpic}
    \hfill
    \begin{overpic}[width=0.45\linewidth]{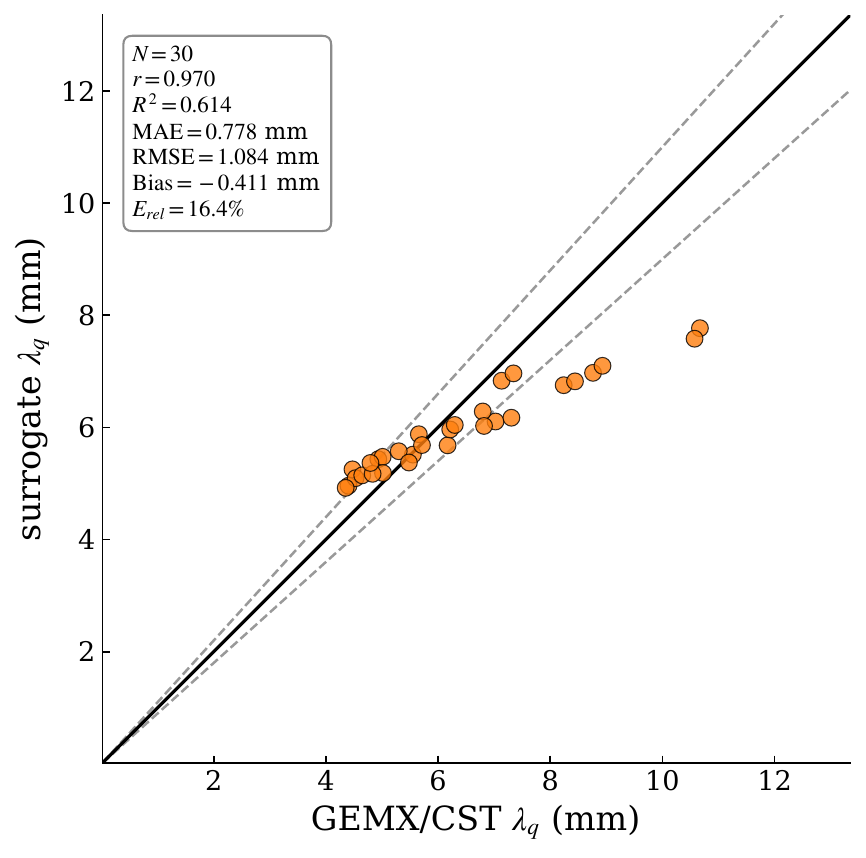}
        \put(2,95){\small\text{(b)}}
    \end{overpic}
    \par\vspace{0.2cm}
    \begin{overpic}[width=0.45\linewidth]{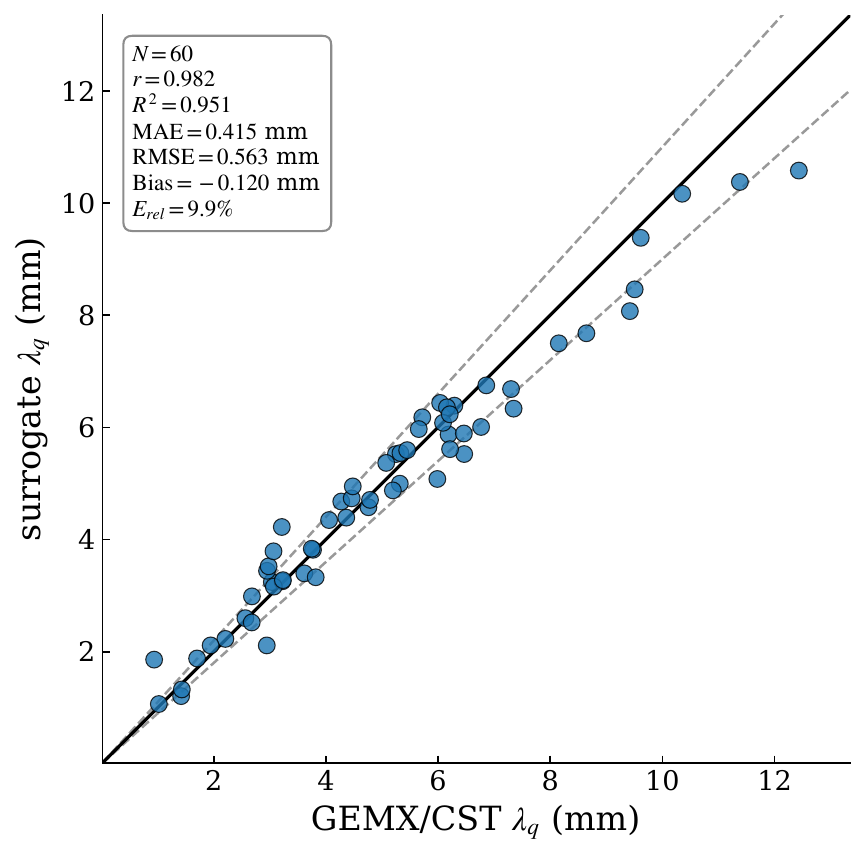}
        \put(2,95){\small\text{(c)}}
    \end{overpic}
    \hfill
    \begin{overpic}[width=0.45\linewidth]{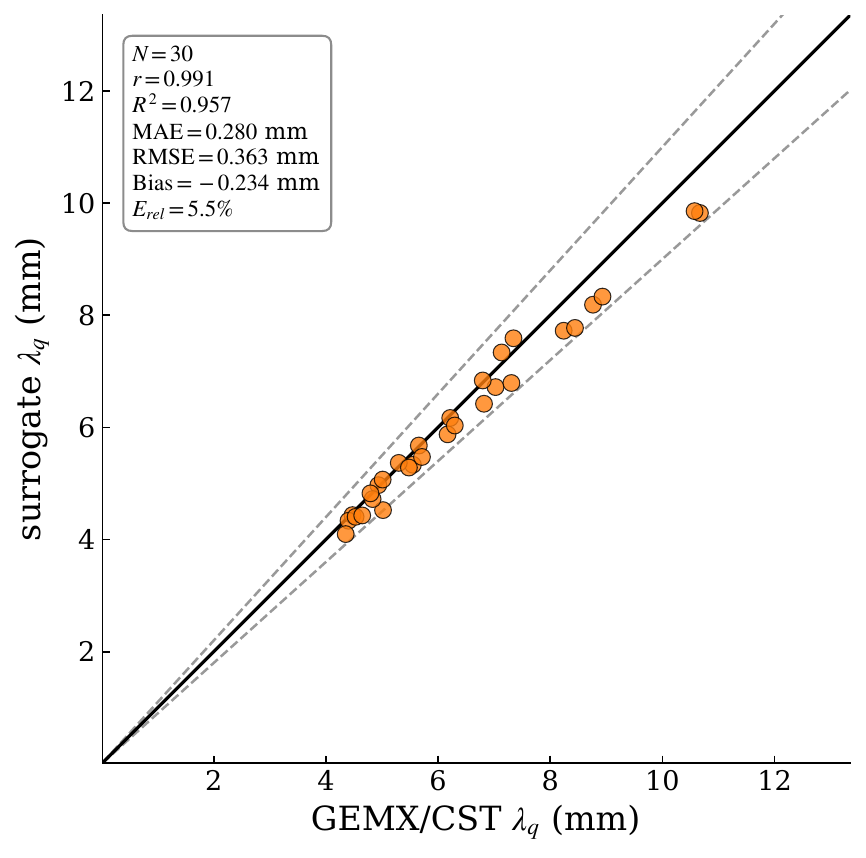}
        \put(2,95){\small\text{(d)}}
    \end{overpic}
    \caption{Predictions of $\lambda_q$ compared with GEMX/CST values at the $60$ interpolation points for the (a) scaling law given in Eq.~\ref{eq:reduced model_power_law} and (c) log-quadratic extension given in Eq.~\ref{eq:reduced model_logquad}. Comparisons of $30$ test extrapolation points are compared for both respective models in (b) and (d).}
    \label{fig:reduced_model_parity}
\end{figure}

Figure~\ref{fig:reduced_model_parity} compares the predictions of the scaling law and the log-quadratic model with the GEMX/CST results for interpolation and extrapolation.
In addition to the metrics in Eq.~\eqref{eq:reduced model_errors}, we report the mean absolute error (MAE) in millimeters,
\begin{equation}
    \mathrm{MAE} = \frac{1}{M}\sum_{i=1}^M |\hat{y}_i-y_i|.
\end{equation}

\subsection{Multiplicative Gaussian-process correction}

A compact baseline with a prescribed functional form may not capture all features of the simulation data, leaving systematic errors that can potentially be learned from the same simulations. 
To assess the extent to which these errors can be reduced, we augment each baseline with a flexible, data-driven bi-fidelity correction that does not prescribe the functional form of the missing dependence. 
A substantial reduction in prediction error would indicate that the baseline fails to capture features of the parametric dependence that are resolved by the available data.
Conversely, if the correction provides little improvement, this suggests that the baseline already captures much of the dependence resolved by the data, provided its errors at the training points are representative of those elsewhere in the parameter domain. 
We employ a multiplicative correction because $\lambda_q$ varies by approximately an order of magnitude across the parameter domain, and all baselines are fitted in logarithmic coordinates to emphasize relative rather than absolute deviations.

For each baseline $b\in\{\hat{\lambda}_q^{\mathrm{scal}}, \hat{\lambda}_q^{\mathrm{lq}}, \hat{\lambda}_q^{\mathrm{lc}}\}$, we compute the multiplicative residuals
\begin{equation}
    r_i=\frac{y_i}{b(\bm{\theta}^{(i)})}
\end{equation}
and fit a separate GP to each set.
All baselines are positive by construction, so the ratios are well defined.
The bi-fidelity corrected reduced models read
\begin{equation}
    \widehat\lambda_{q}^{\mathrm{b, GP}}(\bm{\theta})
    =b(\bm{\theta})\,
    \widehat r_b(\bm{\theta}),
    \label{eq:reduced model_multiplicative_gp}
\end{equation}
where $\widehat r_b$ is the GP posterior mean of the ratio.
The baseline and its correction are learned from the same GEMX/CST data.

Like the baselines, the GP is formulated in the physical parameters.
The training ratios are centered and standardized, and the GP uses the composite covariance kernel
\begin{equation}
\begin{split}
    k(\bm\theta,\bm\theta')={}&
    \sigma_{1/2}^2\exp(-\rho_{1/2})
    \\
    &+\sigma_{3/2}^2(1+\sqrt{3}\rho_{3/2})
    \exp(-\sqrt{3}\rho_{3/2}),
\end{split}
\label{eq:reduced model_composite_kernel}
\end{equation}
with
\begin{equation}
    \rho_\nu^2(\bm\theta,\bm\theta')
    =\sum_{j=1}^{5}\frac{(\theta_j-\theta_j')^2}{\ell_{\nu,j}^2},
    \qquad \nu\in\{1/2,3/2\}.
\end{equation}
The kernel is thus the sum of a Mat\'ern-$1/2$ and a Mat\'ern-$3/2$ component, each with its own variance and five length scales.
Each length scale $\ell_{\nu,j}$ has the units of $\theta_j$ and sets the distance in that parameter over which the correction varies appreciably.
Both components depend on all five inputs jointly, so the sum is not an additive decomposition across parameters.
A nugget of $10^{-8}$ is added to the diagonal of the covariance matrix.
The hyper-parameters are obtained by maximizing the log marginal likelihood of the training data from one fixed initialization and three random restarts.
The length scales are initialized at the interval widths $\Delta_j$ and constrained to $[10^{-3}\Delta_j,10^{3}\Delta_j]$.
Replacing the fixed nugget by a learned white-noise term changes the errors reported below by at most $0.3$ percentage points.
The fitted white-noise term corresponds to a random scatter of $1$--$2\%$ in $\lambda_q$, so these errors are dominated by model error rather than by simulation noise.

\subsection{Prediction accuracy and extrapolation}

Table~\ref{tab:reduced model_accuracy} compares the predictive accuracy of the sparse-grid interpolant, the three regression baselines, and their GP-corrected counterparts.
The sparse-grid interpolant achieves a relative error of $7.95\%$ in interpolation but exhibits a dramatic loss of accuracy in extrapolation, with $E_{\mathrm{rel}}\approx1.7\times10^4\%$.
This behavior is consistent with the rapid growth of high-degree interpolating polynomials beyond the interpolation domain, particularly given the polynomial degrees of eight in $w_b$ and nine in $d_b$.
\begin{table}[htbp]
\centering
\caption{Prediction errors at $60$ interpolation and $30$ extrapolation points generated by Latin hypercube sampling.
RMSEs are scaled by $10^4$ and relative errors expressed in percent.
``GP correction'' denotes the multiplicative correction~\eqref{eq:reduced model_multiplicative_gp} with the composite kernel~\eqref{eq:reduced model_composite_kernel}.}
\label{tab:reduced model_accuracy}
\begin{tabular*}{\linewidth}{@{\extracolsep{\fill}}lrrrr}
\hline\hline
& \multicolumn{2}{c}{Inside domain}
& \multicolumn{2}{c}{Outside domain} \\
\cline{2-3}\cline{4-5}
Model & RMSE & $100E_{\mathrm{rel}}$
      & RMSE & $100E_{\mathrm{rel}}$ \\
\hline
Sparse-grid interpolant              &  4.52 &  7.95 & $1.1\times10^{4}$ & $1.7\times10^{4}$ \\
Scaling law                          & 10.40 & 18.29 & 10.85 & 16.39 \\
Scaling law with GP correction       &  5.25 &  9.22 &  6.45 &  9.75 \\
Log-quadratic                        &  5.63 &  9.91 &  3.63 &  5.49 \\
Log-quadratic with GP correction     &  4.23 &  7.44 &  3.09 &  4.68 \\
Log-cubic                            &  5.72 & 10.07 &  5.93 &  8.96 \\
Log-cubic with GP correction         &  5.70 & 10.02 &  6.02 &  9.10 \\
\hline\hline
\end{tabular*}
\end{table}

The GP correction substantially improves the predictive accuracy of the scaling law, reducing its relative errors from $18.29\%$ to $9.22\%$ in interpolation and from $16.39\%$ to $9.75\%$ in extrapolation.
This improvement suggests that the scaling-law residuals contain systematic structure that the GP can exploit.
The log-quadratic model captures much of this structure in closed form, achieving comparable interpolation accuracy and substantially better extrapolation accuracy than the GP-corrected scaling law.
The multiplicative GP correction further reduces its relative errors to $7.44\%$ and $4.68\%$, respectively.

Increasing the polynomial degree further yields diminishing returns.
Although the log-cubic model achieves a lower relative cross-validation error than the log-quadratic model ($5.3\%$ versus $8.9\%$), its interpolation error is comparable ($10.07\%$ versus $9.91\%$) and its extrapolation error is substantially larger ($8.96\%$ versus $5.49\%$).
The discrepancy between the cross-validation and interpolation errors of the log-cubic model suggests some degree of overfitting.
Retaining all $50$ quadratic and cubic terms ($56$ coefficients in total) yields relative errors of $10.01\%$ and $7.45\%$ in interpolation and extrapolation, respectively.

For both log-cubic models, the GP correction changes the relative errors by less than $0.15$ percentage points.
A possible explanation lies in the learned kernel length scales, which in at least one input direction are much smaller than the typical spacing between training points.
Consequently, the GP correction is strongly localized around the training points, limiting its ability to improve predictions elsewhere.

Overall, the log-quadratic model offers the best balance between model complexity and predictive accuracy.
Its GP-corrected counterpart achieves the lowest prediction errors on both test sets, matching the interpolation accuracy of the sparse-grid interpolant while retaining predictive accuracy beyond the training domain.

\section{Assessing the $t=0$ particle launch approximation}
\label{Validation}

\begin{figure}[ht]
    \centering
    \begin{overpic}[scale=0.32]{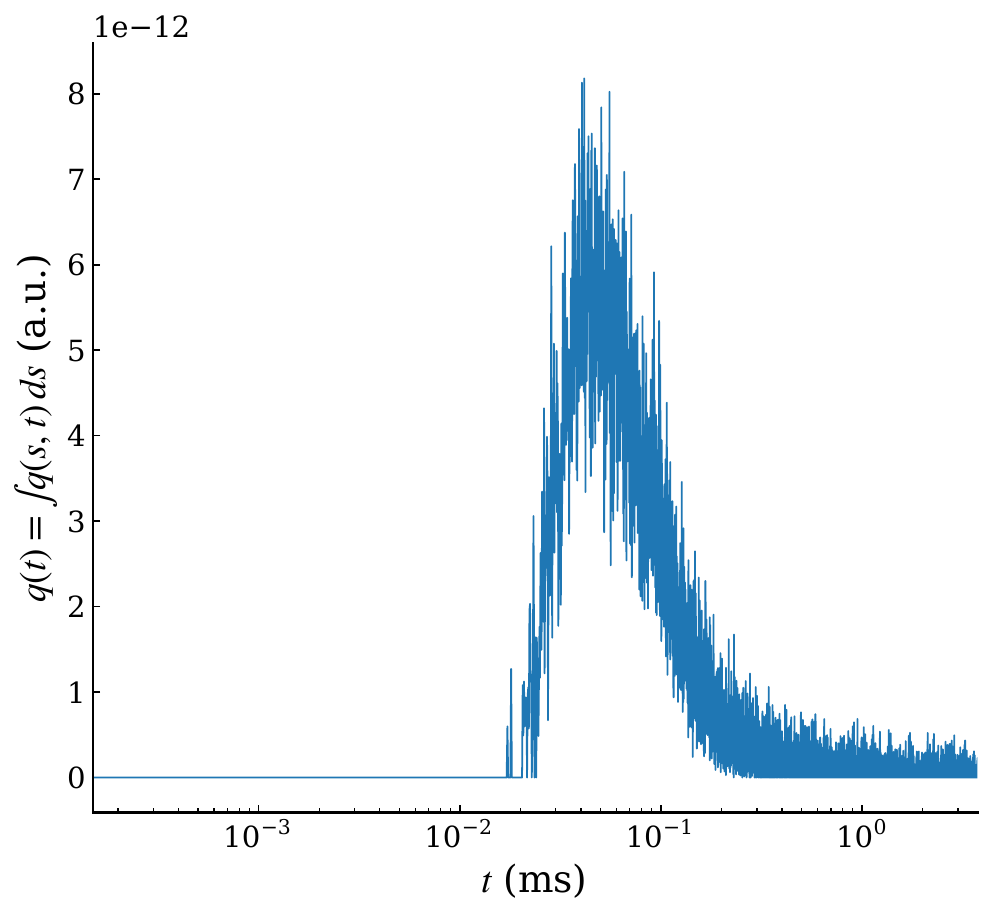}
        \put(0.2,92){\small\text{(a)}}
    \end{overpic}
    \begin{overpic}[scale=0.32]{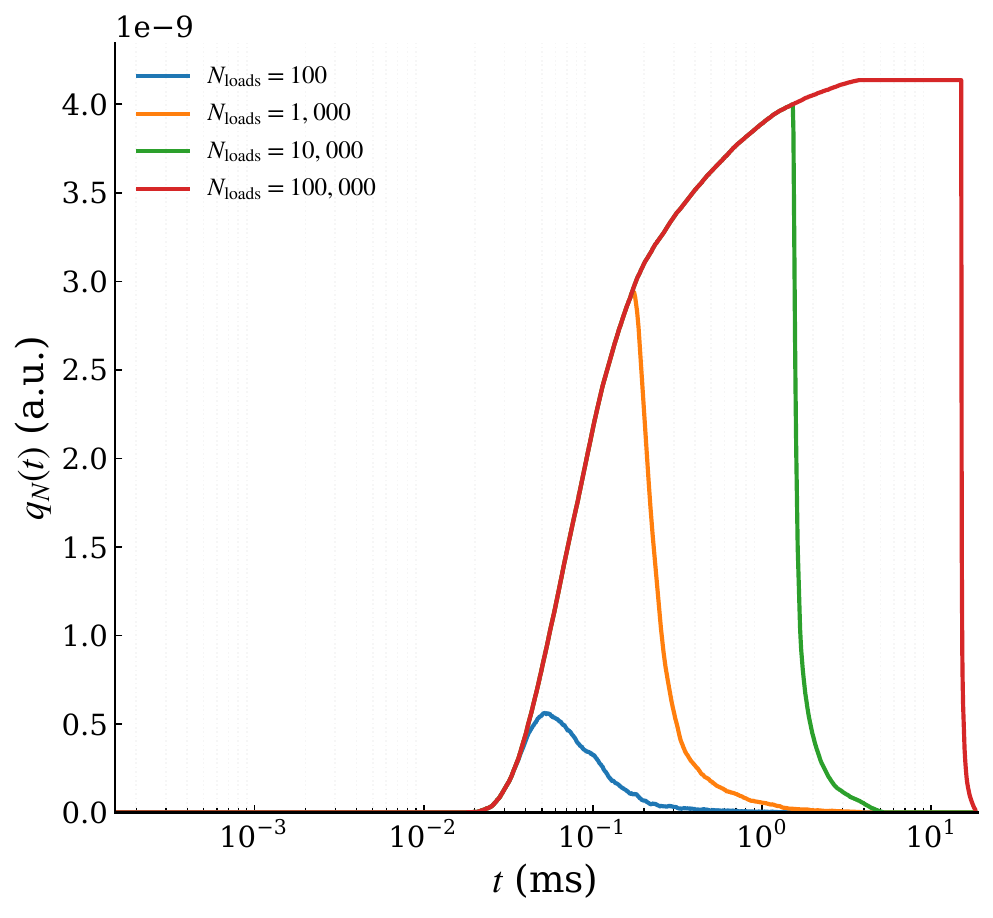}
        \put(0.2,92){\small\text{(b)}}
    \end{overpic}
    \begin{overpic}[scale=0.32]{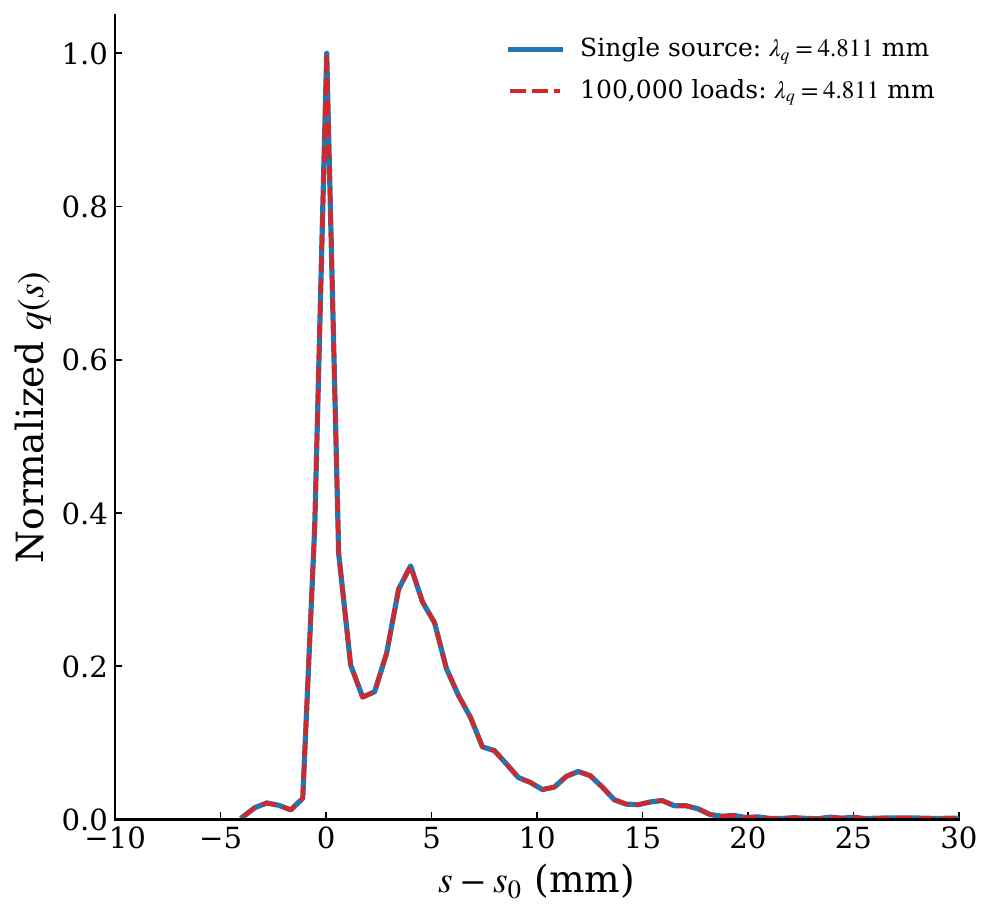}
        \put(0.2,92){\small\text{(c)}}
    \end{overpic}
    \caption{(a) Total heat flux to divertor plate over time for a single particle load at $t=0$. (b) Saturation of total heat flux to divertor plate for many consecutive particle loads, $q_N(t) = \sum_{k=0}^{N-1} q(t-k\Delta t)$. (c) Normalized heat flux mapped back to the outer midplane. $t=0$ launch and loading until total heat flux saturates produces the same heat flux distribution at divertor plate.}
    \label{fig:sourcing_saturation}
\end{figure}

In Ref.~\cite{FENG_2026}, particles were launched at $t=0$ and run transiently, using a histogram of all particles hitting the plate to determine the heat flux distribution as described by Eqs.~\ref{eq:histogram} and \ref{eq:lambda_q}. We used the $t=0$ particle launch method in Sec.~\ref{Parameter Scans}, which is reasonable since a steady source would be equivalent to sequential $t=0$ launches at each timestep as shown in Fig.~\ref{fig:sourcing_saturation}. Particle sourcing every timestep will eventually approach a steady-state heat flux. The details of the equivalence of the $t=0$ launch method and a steady source in determining steady-state heat flux distribution is discussed further in Appendix~\ref{app:sourcing_equivalence}.

However, a particle distribution loaded at $t=0$ experiences a different blob configuration than a particle distribution loaded at later times. More precisely, the $t=0$ launch method assumes that the average parallel particle transit time in the SOL is slow compared to the characteristic time between successive blob generations, $\tau_b << \tau_\parallel \sim L_\parallel / v_\parallel$. When the characteristic evolution of the fluctuating cross-field transport is short compared with the particle transit time, particles may sample a broad range of blob configurations before reaching the divertor. 
When these timescales become comparable, there is relatively slow mixing of the fields and particles sample fewer phases of the blob configuration.

\subsection{Discrepancy analysis}

To understand where these assumptions break down in parameter space, we compare the resulting $\lambda_q$ from two sourcing models, with $\lambda_q^\text{SS}$ obtained from the $t=0$ single launch case as was used in Sec.~\ref{Parameter Scans}, and $\lambda_q^\text{CS}$ obtained from a constant sourcing, steady-state model. 
In the constant source model, GEMX/CST specifications are the same as was used in the single source runs, along with the total number of blobs. 
For each timestep, $N_\mathrm{ions}=100$ particles are loaded in the same thin annulus about the LCFS. We again apply the dimension-adaptive sensitivity-driven sparse grid for the global sensitivity analysis of $\lambda_q^\text{CS}$ with refinement tolerances $\mathbf{tol}$ again set to $10^{-4}~\text{mm}^2$. Parameter inputs are the same as the single source formulation, specified in Table~\ref{tab:uq_parameters}.

\begin{figure}
    \centering
    \includegraphics[width=0.45\linewidth]{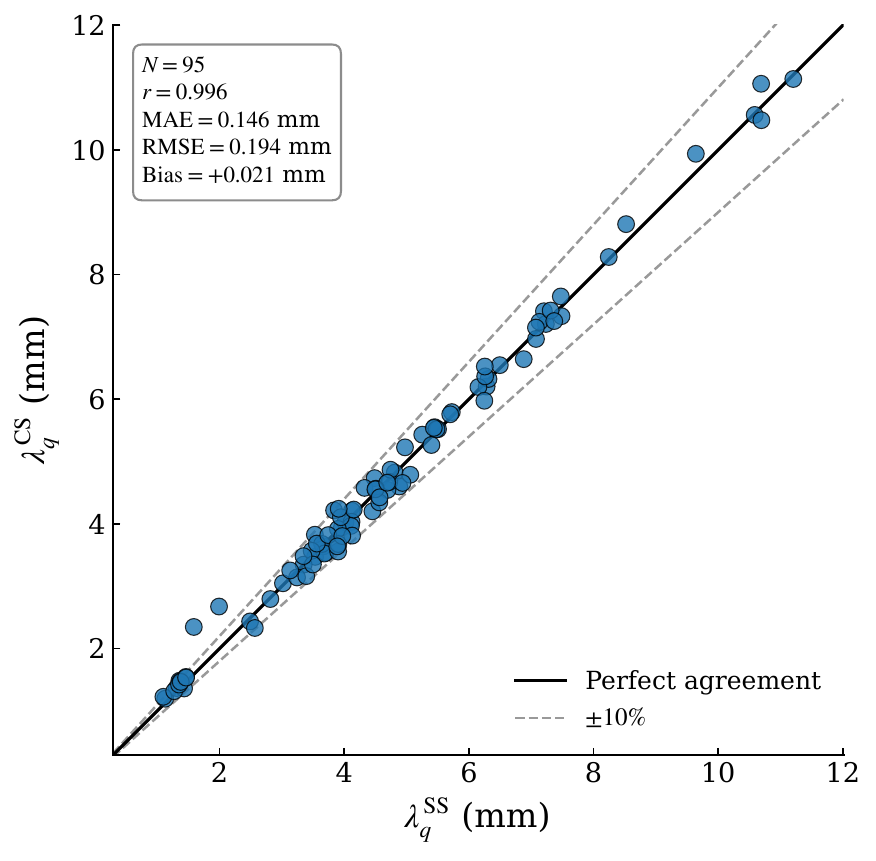}
    \caption{Relative agreement in predictions of $\lambda_q$ when particles are launched at $t=0$ $(\lambda_q^\text{SS})$ and when they are constantly sourced $(\lambda_q^\text{CS})$.}
    \label{fig:matched_point_parity}
\end{figure}

Due to the difference in the particle sourcing, the adaptive grid refinement process differs in the analysis of the two models as Sobol' sensitivity indices are calculated. The expensive nature of the constant source runs also prohibited a large number of simulations, where $N_\mathrm{tr}^\text{CS}=148$, with an average run time of $1.68$ hours on a single GPU. These large computation times were needed for the heat flux to reach a statistical steady state.
Therefore, between all selected grid points for each model, only $N=95$ are matching points in the parameter space. 
Figure~\ref{fig:matched_point_parity} shows the parity in prediction of $\lambda_q$ for each sourcing model. From this dataset we find that the $\mathrm{RMSE}=0.1941$ mm and $\mathrm{MAE}=0.1462$ mm between both models. 

\begin{figure}
    \centering
    \includegraphics[width=0.84\linewidth]{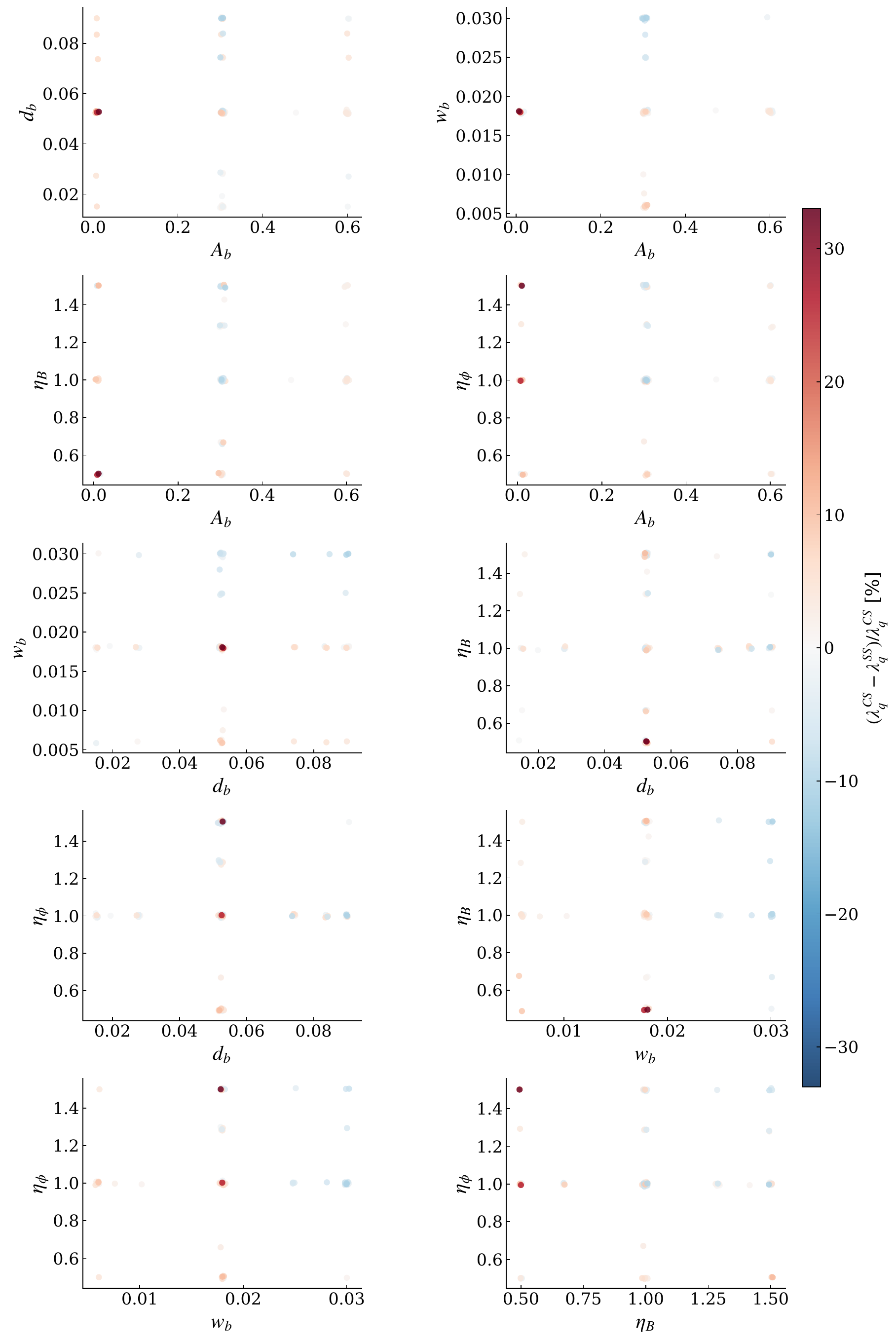}
    \caption{Relative error between matched point predictions of constant source $\lambda_q^\text{CS}$ and single source $\lambda_q^\text{SS}$. Random jitter of $0.5\%$ of the parameter range is applied to see overlapping points.}
    \label{fig:matched_point_error}
\end{figure}

Figure~\ref{fig:matched_point_error} plots the relative error of the $N=95$ matching points as pair-wise two-dimensional projections of the five-dimensional input space. The two-dimensional projection planes correspond to all input pairs $\{ \theta_i,\theta_j\}$. We find the maximum positive and negative relative errors between the models to be $32.38 \%$ and $-10.14 \%$ respectively, with a median relative error of $3.095 \%$. 
Here, positive relative error corresponds to an under prediction by the lower-fidelity single source launch. The point with the maximum absolute error had input parameters specified as $A_b = 0.01$, $d_b = 5.25$ cm, $w_b = 1.8$ cm, $\eta_B = 0.5$, and $\eta_\phi = 1.5$. This corresponds to a nominal point in blob width and propagation domain but a boundary point in blob amplitude and scalings of magnetic field and electrostatic potential. 

\subsection{Steady source global sensitivity analysis}

Because of the expensive nature of using a steady source, the refinement level achieved by the adaptive sparse grid was not to the degree achieved for the $t=0$ launch, making a direct numerical comparison of the sensitivity structure difficult.
However, Sobol' decomposition of the steady source output does provide insight into the sensitivity of predicting $\lambda_q$ with a more physical model.  
The resulting first- and total-order Sobol' indices for the constant source formulation are given in Table~\ref{tab:Sobol Values constant source}.  
The final sparse grid for the constant source model gives $\mathbb{E}[\lambda_q]\approx5.084$\,mm and a standard deviation of $2.470$\,mm, i.e., a coefficient of variation of $48.58$\%. These results almost exactly match what was seen for the single source scan, indicating that propagated uncertainty from the input parameters was preserved between both sourcing schemes.

\begin{table}[htbp]
\centering
\caption{First- and total-order Sobol' indices with corresponding interaction gaps for the constant source.}
\label{tab:Sobol Values constant source}
\begin{tabular*}{\linewidth}{@{\extracolsep{\fill}}cccc}
\hline\hline
Input Parameter & $S^T_i$ & $S_i$ & Interaction Gap [\%] \\
\hline
$w_b$        & 0.0305 & 0.0129 & 57.70 \\
$A_b$        & 0.6219 & 0.5822 & 6.384 \\
$d_b$        & 0.2706 & 0.2350 & 13.16 \\
$\eta_B$     & 0.1347 & 0.0986 & 26.80 \\
$\eta_\phi$  & 0.0095 & 0.0051 & 46.32 \\
\hline\hline
\end{tabular*}
\end{table}

\begin{figure}[ht]
    \centering

    \begin{overpic}[scale=0.85]{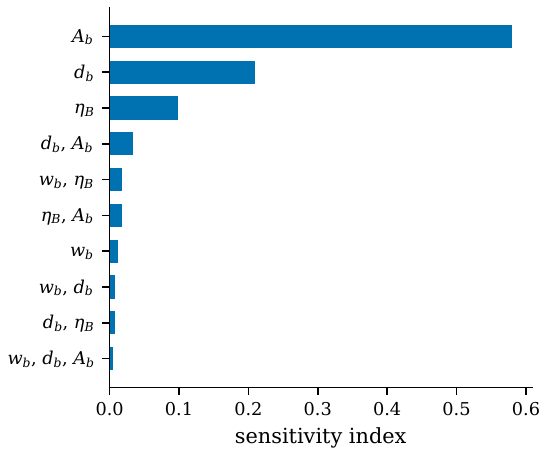}
        \put(3,82){\small\text{(a)}}
    \end{overpic}
    \begin{overpic}[scale=0.85]{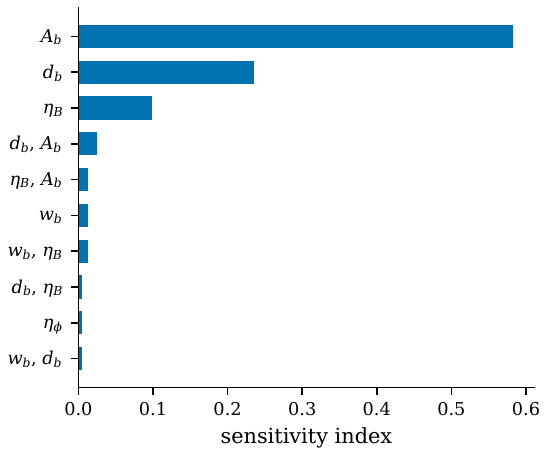}
        \put(3,82){\small\text{(b)}}
    \end{overpic}

    \caption{Ten largest Sobol' sensitivity indices 
    (single effects and interactions) for (a) $t=0$ launch 
    and (b) steady source model.}
    \label{fig:largest_indices_comp}
\end{figure}

As with the single source model, the constant source model is also predominantly additive over the parameter domain with first-order effects accounting for $93.38\%$ of the output variance in $\lambda_q$, indicating that there are less interactions between parameters than was seen for the single source scan. The sensitivity structure has changed in the relative ordering between both sourcing models as well. The first four largest sensitivity indices match, with blob amplitude, blob propagation domain, magnetic field scaling and the interaction between $A_b$ and $d_b$ in agreement. Ignoring the relative ordering, the list of the top ten indices match between both models despite the constant source formulation replacing the third-order contribution of $S_{w_b,d_b,A_b}$ with a direct sensitivity to the scaling of the SOLPS electrostatic field, as shown in Fig.~\ref{fig:largest_indices_comp}.

Figure~\ref{fig:matched_point_error} not only plots the relative error between both sourcing models but also shows where in parameter space both models needed higher resolutions to gather sensitivity information.
Despite blob amplitude exhibiting the largest contribution to the output variance, the shared model grid resolution shows relatively few distinct points in this direction.
Meanwhile, blob width had a small direct effect, but the largest amount of shared grid points between both sourcing formulations, indicating a more complicated nonlinear dependence and that interactions had required further refinement in both sourcing schemes.

The comparison between both particles sourcing formulations demonstrates that a substantial reduction in computational expense can be achieved while retaining comparable predictions of $\lambda_q$, statistical moments, and the dominant sensitivity structure, despite differences existing in small interaction indices.

\section{Summary and future work}
\label{conclusion and discussion}

Forward uncertainty quantification and global sensitivity analysis of the GEMX/CST model was performed using  sensitivity-driven adaptive sparse grids. 
It was found that blob amplitude, blob propagation domain, and the scaling of the equilibrium magnetic field are the dominant contributing parameters to variance in $\lambda_q$. 
Variation in blob amplitude directly varies the blob induced radial $\mathbf{E}\times\mathbf{B}$ drift of particles and variation in the blob propagation domain contributes to the rate in which particles are interacting with blobs in the SOL. 
Sensitivity to the scale of the magnetic field was expected and has been previously established in Refs.~\cite{FENG_2026,Eich_2011,Goldston_2012}. Higher order sensitivity indices that describe variance contributions between parameters contribute less then $10\%$ to the total output variance. 
We found weak sensitivity to the poloidal blob size due to a drop in the electrostatic potential as the width increases, canceling the fact that more particles are interacting with blobs. 

Over the prescribed parameter domain specified in Table~\ref{tab:uq_parameters}, the GEMX/CST simulation can be reduced to cheaper models while maintaining the relevant physics, propagated parameter uncertainty, and sensitivity structure. 
Both a steady source and the single $t=0$ launch method were shown to predict the same $\lambda_q$ with relatively small amounts of error and nearly identical statistical moments of mean and variance. 
The largest relative discrepancies occurred predominantly at small blob amplitudes, reduced scalings of the magnetic field, and large scalings of the SOLPS electrostatic potential. 

For the resolution achieved in the parameter scans, only $306$ single-source GEMX/CST runs were used versus the $100,000$ runs that would have been needed if a full tensor-product parameter scan was done. 
A lower-fidelity interpolant for fast evaluations of the SOL width inside the parameter domain was obtained from the sparse-grid approach. 

The GEMX/CST model was further reduced with a series of compact regression reduced models along with multiplicative Gaussian-processes to further reduce predictive error. 
Here, a log-quadratic scaling law was found to predict $\lambda_q$ with the least amount of error and maintain second order interactions between parameters while not over fitting the model as was found with a log-cubic formulation. 
Further, the regression reduced models were able to extrapolate values of $\lambda_q$ outside of the training domain with better accuracy relative to the surrogate provided by the sparse-grid. 
The sparse-grid polynomial surrogate was not constructed to accurately predict $\lambda_q$ for input parameters outside the training domain.    

The results presented here only include collisionless ions and uniform blobs. Future work will include electrons and plasma-neutral interactions in the SOL as well as a statistical blob model both in amplitude and position. 
The approximate agreement between the sensitivity structures of the two particle sourcing formulations motivates further investigation of the preservation of the global sensitivity structure, more work is needed to further investigate this with a more realistic GEMX/CST model.  

\begin{acknowledgments}
This research was supported by the Frontiers in Leadership
Gyrokinetic Simulation project, Scientific Discovery through
Advanced Computing program, U.S. Department of Energy (DOE)
Contract DE-SC0024425, and by the U.S. Department of energy Fusion Innovation Research Engine Collaborative, ``Advanced Profile Prediction for Fusion Pilot Plant Design (APP-FPP)", via MIT subcontract under award No. DE-SC0025853.
Part of this research was performed while I.-G.~F. and S.~P. were visiting the Institute for Pure and Applied Mathematics (IPAM), which is supported by the National Science Foundation (Grant No. DMS-1925919/2422832).

\end{acknowledgments}

\appendix
\section{GEMX/CST particle dynamics}
\label{app:GEMX_particles}
The GEMX/CST code utilizes a structured grid in cylindrical coordinates, $(R,Z,\zeta)$, for fast particle gather-scatter operations and fast time to solutions.
The particle motion dynamics in GEMX/CST are characterized by the following guiding center equations:
\begin{equation}
\label{eq:velocity_eqm}
    \frac{d\mathbf{X}}{dt} = \frac{v_\parallel}{B^*_\parallel}\mathbf{B}^* + \frac{1}{qBB^*_\parallel}\left [ \mu\mathbf{B}\times\nabla B + q \bar{\mathbf{E}}\times\mathbf{B} \right],
\end{equation}

\begin{equation}
\label{eq:parallel_acceleration}
    \frac{dv_\parallel}{dt} = \frac{1}{mB_\parallel^*} \mathbf{B}^*\cdot \left ( q\bar{\mathbf{E}} - \mu \nabla B \right ),
\end{equation}

\begin{equation}
    \mathbf{B}^* = \mathbf{B} + \frac{mv_\parallel}{q} \nabla\times\hat{b}.
\end{equation}

Here, $\mathbf{X}$ is the particle guiding center, $v_\parallel$ is the parallel velocity, $\mu$, the magnetic moment, $q$, the charge, and $m$, the particle mass. 
The parallel component of the guiding center corrected magnetic field is  $B_\parallel^* = \hat{b}\cdot\mathbf{B}^*$, and $\bar{\mathbf{E}}$ is the gyro-averaged electric field about the particles guiding center. 

\section{Steady state heat flux equivalence}
\label{app:sourcing_equivalence}

At each timestep, particles are loaded at the LCFS, sampled from the same loading distribution $g(\mathbf{x},\mathbf{v})$. Let $f(\mathbf{x},\mathbf{v},t)$ be the distribution of particles in the SOL, with dynamics governed by

\begin{equation}
    \label{eq:distribution_dynamics_with_source}
    \frac{\partial f}{\partial t} = \mathcal{L}_\mathbf{\theta}(t)f + S(\mathbf{x},\mathbf{v},t),
\end{equation}

where $\mathcal{L}_\mathbf{\theta}$ encodes information from the background fields and superimposed blob dynamics,

\begin{equation}
\label{eq:L_theta}
    \mathcal{L}_\theta (t)f = -\frac{\partial \mathbf{X}}{\partial t} \cdot \nabla f - \frac{\partial v_\parallel}{\partial t} \frac{\partial f}{\partial v_\parallel}.
\end{equation}

Here, $\partial \mathbf{X}/\partial t$ and $\partial v_\parallel/\partial t$ are solved with Eqs.~\ref{eq:velocity_eqm} and ~\ref{eq:parallel_acceleration}. Because we do not self-consistently solve for the fields, $\mathcal{L}_\mathbf{\theta}$ is independent of $f$.
Under the assumption that blobs are rapidly evolving relative to the particle distribution in the SOL, sufficiently mixing blob configurations allow for the time average of the fluctuating fields, $\langle\mathcal{L}_\theta\rangle$, provided the configurations of blobs and particles decorrelate sufficiently. $S(\mathbf{x},\mathbf{v},t)$ is the source rate of particles sampled from the initial distribution $g$, such that $\int d\mathbf{x}d\mathbf{v} g(\mathbf{x},\mathbf{v}) = 1$. The single source rate, $S_\text{SS}(\mathbf{x},\mathbf{v},t)$ and constant source rate, $S_\text{CS}(\mathbf{x},\mathbf{v},t)$ are given as

\begin{equation}
    S_\text{SS}(\mathbf{x},\mathbf{v},t) = N_\text{SS}g(\mathbf{x},\mathbf{v})\delta(t-t_0),
    \qquad
    S_\text{CS}(\mathbf{x},\mathbf{v},t) = \dot{N}_\text{CS}g(\mathbf{x},\mathbf{v})H(t-t_0).
\end{equation}

Here, $N_\text{SS}$ is the number of particles loaded at time $t_0$, $\dot{N}_\text{CS}$ is the sourcing rate of particles, $\delta(t-t_0)$ is the Dirac delta function, and $H(t-t_0)$ is the Heaviside function. In practice, the constant source rate can be written in the discrete limit, $S_\text{CS}(\mathbf{x},\mathbf{v},t) = N_\text{CS}g(\mathbf{x},\mathbf{v})\sum_i \delta(t-t_i)$. To calculate the heat-flux at the divertor with location $s$ at time $t$, we define a linear heat-flux operator,

\begin{equation}
    q(s,t) = \mathcal{J}_s [f(\mathbf{x},\mathbf{v},t)],
\end{equation}

such that the energy deposited by independent particles is additive. For the single source formulation, solving Eq.~\ref{eq:distribution_dynamics_with_source}, we find that the total deposited heat-flux is   

\begin{equation}
    \label{eq:single_source_heatflux}
    Q_{SS}(s) = N_{SS} \int_{0}^\infty \mathcal{J}_s[e^{\tau \langle\mathcal{L}_\mathbf{\theta}\rangle}g(\mathbf{x},\mathbf{v})]d\tau,
\end{equation}

where $\tau = t - t_0$. For the constant source formulation, we exploit the additive nature of the energy deposition and recognize that the dynamics for a particle distribution loaded at time $t_0$ can be described as $f(\mathbf{x},\mathbf{v},t) = N_\text{CS}e^{(t-t_0)\langle\mathcal{L}_\mathbf{\theta}\rangle}g(\mathbf{x},\mathbf{v})$. Thus, for constant particle injections over time, the full distribution can be written as $f(\mathbf{x},\mathbf{v},t) = \dot{N}_\text{CS} \int_{0}^{t-t_0} e^{\tau\langle\mathcal{L}_\mathbf{\theta}\rangle}g(\mathbf{x},\mathbf{v}) d\tau$. Therefore, the total heat-flux at time $t$ is

\begin{equation}
    \label{eq:constant_source_instant_heatflux}
    q_\text{CS}(s,t) = \dot{N}_\text{CS} \int_0^{t-t_0} \mathcal{J}_s [e^{\tau \langle\mathcal{L}_\mathbf{\theta}\rangle}g(\mathbf{x},\mathbf{v})] d\tau .
\end{equation}

At sufficiently long times, particles in the SOL will reach a steady state due to particles leaving the system as they hit the divertor plate, see Fig.~\ref{fig:sourcing_saturation}, thus taking the limit of Eq.~\ref{eq:constant_source_instant_heatflux} as $t\rightarrow\infty$, we get the steady state heat-flux for the constant source,

\begin{equation}
    q^\infty_\text{CS}(s) = \dot{N}_\text{CS} \int_{0}^\infty \mathcal{J}_s[e^{\tau\langle\mathcal{L}_\mathbf{\theta}\rangle}g(\mathbf{x},\mathbf{v})]d\tau.
\end{equation}

Therefore, we can relate the heat-fluxes between both models and find they differ by a numerical constant $q^\infty_\text{CS}(s) = \frac{\dot{N}_\text{CS}}{N_\text{SS}} Q_\text{SS}(s)$. Thus, solving Eq.~\ref{eq:lambda_q} with the found heat-fluxes gives the same $\lambda_q$ with the assumption of static background fields.

\bibliography{ref}

\end{document}